\documentclass[journal=rsm]{CUP-JNL-DTM}%

\usepackage{graphicx}
\usepackage{multicol,multirow}
\usepackage{amsmath,amssymb,amsfonts}
\usepackage{mathrsfs}
\usepackage{amsthm}
\usepackage{rotating}
\usepackage{appendix}
\usepackage{ifpdf}
\usepackage[T1]{fontenc}
\usepackage{newtxtext}
\usepackage{float}
\usepackage{newtxmath}
\usepackage{textcomp}
\usepackage{xcolor}
\usepackage{lipsum}
\usepackage[colorlinks,allcolors=blue]{hyperref}

\theoremstyle{definition}

\numberwithin{equation}{section}

\usepackage[ruled,vlined]{algorithm2e}
\usepackage{multirow}
\usepackage{makecell}
\usepackage{filecontents}

\usepackage{xcolor}
\usepackage{soul}
\usepackage[most]{tcolorbox}

\usepackage{enumitem}
\definecolor{summaryblue}{RGB}{0, 91, 155}

\newtcolorbox{nmasummary}[1][]{
    enhanced,
    breakable,
    frame hidden,
    colback=white,
    boxrule=0.5pt,
    arc=0mm,
    left=3mm,
    right=3mm,
    top=2mm,
    bottom=2mm,
    before skip=8pt,
    after skip=8pt,
    title={Summary of NMA network properties},
    colbacktitle=summaryblue,
    coltitle=white,
    fonttitle=\bfseries,
    title filled,
    titlerule=0pt,
    toptitle=2mm,
    bottomtitle=2mm,
    borderline west={0.5pt}{0pt}{black},
    borderline east={0.5pt}{0pt}{black},
    borderline north={0.5pt}{0pt}{black},
    extras unbroken={
        borderline south={0.5pt}{0pt}{black}
    },
    extras first={
        borderline south={0pt}{0pt}{white}
    },
    extras middle={
        borderline north={0.5pt}{0pt}{black},
        borderline south={0pt}{0pt}{white}
    },
    extras last={
        borderline north={0.5pt}{0pt}{black},
        borderline south={0.5pt}{0pt}{black}
    },
    #1
}

\newcommand{\summaryheading}[1]{%
    \par\medskip
    {\noindent\color{summaryblue}\bfseries #1\par}
    \vspace{-1mm}
}

\newenvironment{summarylist}{%
    \begin{itemize}[
        leftmargin=5mm,
        label=\textbullet,
        itemsep=1pt,
        topsep=1pt,
        parsep=0pt
    ]
}{%
    \end{itemize}
}

\usepackage{comment,xfrac,xcolor}

\usepackage{tikz}
\tikzset{
    treat/.style={
        circle,
        draw,
        minimum size=6mm,
        inner sep=0pt,
        thick,
        font=\small
    }
}
\usetikzlibrary{fit, positioning}
\usepackage{subcaption}
\usepackage{float}

\jname{Data/Math}
\articletype{RESEARCH ARTICLE}
\jyear{YEAR}

\begin{document}

\begin{Frontmatter}

\title{The structure of treatment-trial networks in network meta-analysis}

\author[1]{Xinrui Shi}
\author[2]{Monika Halicka} 
\author[3]{Christopher Leveaux}
\author[2]{Katie Webster} 
\author[4]{Anastasis Stefanou}
\author[5]{Adriani Nikolakopoulou}
\author[5]{Theodoros Papakonstantinou} 
\author[1]{Ayalvadi Ganesh} 
\author[2]{Annabel L Davies}

\authormark{Author Name1 \textit{et al}.}

\address[1]{\orgdiv{School of Mathematics}, \orgname{University of Bristol}, \orgaddress{\city{Bristol}, \country{UK}}}

\address[2]{\orgdiv{Department of Population Health Sciences, Bristol Medical School}, \orgname{University of Bristol}, \orgaddress{\city{Bristol}, \country{UK}}}

\address[3]{\orgdiv{Bradford Teaching Hospitals}, \orgname{NHS Foundation Trust}, \orgaddress{ \country{UK}}}

\address[4]{\orgdiv{2nd Department of Psychiatry, School of Medicine}, \orgname{Aristotle University of Thessaloniki}, \orgaddress{\city{Thessaloniki}, \country{Greece}}}

\address[5]{\orgdiv{Department of Hygiene, Social and Preventive Medicine and Medical Statistics, School of Medicine}, \orgname{Aristotle University of Thessaloniki}, \orgaddress{\city{Thessaloniki}, \country{Greece}}}

\authormark{Shi et al.}

\keywords{network meta-analysis, graph theory, network structure, bipartite graph}


\abstract{Network structure can affect the performance of network meta-analysis (NMA) methods, but the typical structural properties of NMA networks have not been systematically characterised. 
We analyse the structure of 300 NMAs published in 2023 and compare them with 300 networks generated at random. 
The random networks are constrained to preserve the distributions of the numbers of treatments, trials, and trial arms in the empirical sample.  
Inspired by similar work in the field of network science, we characterise the degree distributions of treatments and trials using both the unipartite and bipartite representations of NMA.
We also inspect the distributions and scaling properties of a range of network metrics including density, clustering, average path length, and assortativity.
Compared with random networks, we find that NMAs tend to involve more repeated observations of the same treatment comparisons leading to less dense and more asymmetric networks. 
NMA networks also typically have a small number of highly connected treatments (hubs) linking to a large number of sparsely connected treatments (peripheries) forming star-like structures.
These findings suggest that 
the characteristic properties of NMA networks cannot be explained by simple random network models. 
Accounting for these structural characteristics may therefore be important when generating realistic networks for NMA simulation studies and when evaluating NMA methods.}

\end{Frontmatter}

\section*{Highlight}
\textit{What is already known}
\begin{itemize}
    \item Network structure can affect the performance of network meta-analysis (NMA) methods. Previous studies have reported simple structural characteristics of unipartite NMA networks. 
\end{itemize}
\textit{What is new}
\begin{itemize}
    \item We investigate 300 published NMA networks using both unipartite and bipartite representations, focusing on structural properties widely studied in other networked systems but not yet investigated in NMA.
    \item We compare the published NMA networks with those generated from a null model in which trial arms are assigned at random. Differences between the published networks and null model allow us to identify structural patterns that are characteristic of NMA networks and cannot be explained by random allocation alone.
\end{itemize}
\textit{Potential impact for Research Synthesis Methods readers}
\begin{itemize}
    \item Our findings highlight key structural properties that should be considered in future investigations of how network structure influences NMA performance.
    \item They also motivate and inform the development of more realistic network-generating algorithms that reproduce these properties, which could improve the relevance and efficiency of NMA simulation studies.
\end{itemize}



\section{Introduction}
Network meta-analysis (NMA) is a technique from medical statistics for combining evidence from multiple trials that compare treatment options for the same condition. \supercite{Hig:White:1996, Lu:Ades:2004, TSD2}  
NMA makes use of indirect evidence to draw comparisons between treatments that have never been directly compared in a trial.
Indirect evidence refers to the idea that if we know, for example, that treatment A is better than treatment B (from trials comparing A and B) and that B is better than C (from trials comparing B and C), then we can infer that A is better than C, and by how much.
By combining all the direct and indirect evidence about a set of treatments, NMA produces a coherent ranking of all the treatments and more precise estimates of their effects. \supercite{CochraneBook}

\begin{figure}[h]
\centering
\begin{subfigure}[b]{0.45\textwidth}
\centering
    \begin{tikzpicture}[
        treat/.style={circle, draw, minimum size=7mm, inner sep=0pt},
        thick, baseline=(current bounding box.center)
    ]

    \node[treat] (A) at (1.5, 1.5) {A};
    \node[treat] (B) at (0, 0) {B};
    \node[treat] (C) at (3, 0) {C};
    \node[treat] (D) at (1.5, 3) {D};
    
    \draw (A) -- (B);
    \draw (A) -- (C);
    \draw (B) -- (C);
    \draw (A) -- (D);

  \draw[line width=1.6pt] (B) -- node[midway, below, font=\scriptsize, draw=none, fill=none] {2} (C);
  \draw[line width=0.6pt] (A) -- node[midway, above, font=\scriptsize, draw=none, fill=none] {1} (B);
   \draw[line width=0.6pt] (A) -- node[midway, above, font=\scriptsize, draw=none, fill=none] {1} (C);
    \draw[line width=0.6pt] (A) -- node[midway, left, font=\scriptsize, draw=none, fill=none] {1} (D);

    \end{tikzpicture}
\caption{Unipartite graph}
\end{subfigure}
\hfill
\begin{subfigure}[b]{0.45\textwidth}
\centering
    \begin{tikzpicture}[
        trial/.style={rectangle, draw, minimum width=7mm, minimum height=7mm, inner sep=0pt},
        treat/.style={circle, draw, minimum size=7mm, inner sep=0pt},
        thick, baseline=(current bounding box.center)
    ]
    
    \node[draw=none] at (2.5,2) {\textbf{Trials}};
    \node[draw=none] at (2.5,-2) {\textbf{Treatments}};

    \node[trial] (T1) at (0.5,1) {1};
    \node[trial] (T2) at (2.5,1) {2};
    \node[trial] (T3) at (4.5,1) {3};

    \node[treat] (A) at (0,-1) {A};
    \node[treat] (B) at (1.7,-1) {B};
    \node[treat] (C) at (3.3,-1) {C};
    \node[treat] (D) at (5,-1) {D};

    \draw (T1)--(A);
    \draw (T1)--(B);
    \draw (T1)--(C); 
    \draw (T2)--(A);
    \draw (T2)--(D);
    \draw (T3)--(B);
    \draw (T3)--(C);
    \end{tikzpicture}
\caption{Bipartite graph}
\label{fig:bi_graph_example}
\end{subfigure}

\caption{Two representations of an example NMA network with $N=4$ treatments, (A, B, C, D), compared in $M=3$ trials: trial 1 compares A, B and C; trial 2 compares A and D; trial 3 compares B and C. Panel (a) is a unipartite graph, where nodes represent treatments and edges represent direct comparisons between treatments in trials. Edges are labelled by their weight indicating the number of trials comparing those two treatments. Panel (b) shows the corresponding bipartite graph, where rectangular nodes represent trials, circular nodes represent treatments, and edges represent the arms of trials.}
\label{fig:graph_examples}
\end{figure}
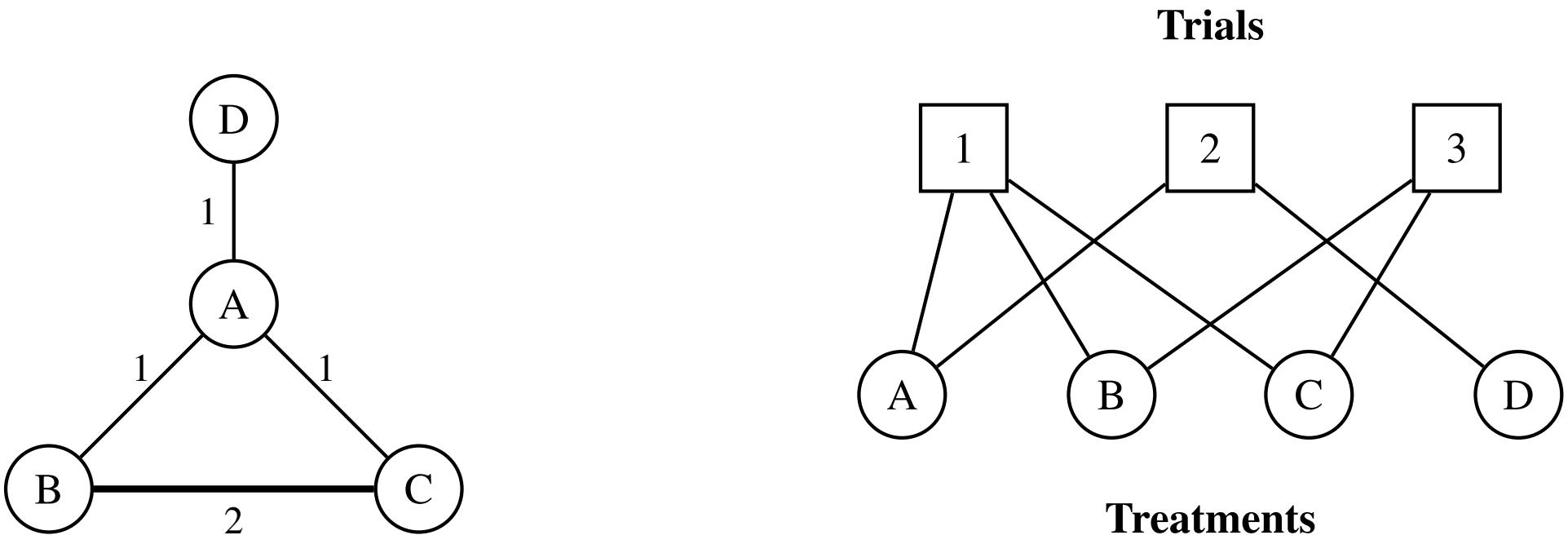

Typically, we represent the data for an NMA as a graph $G=(V,E)$, where nodes \(V=\{v_1,\dots,v_N\}\) represent treatments and edges \(E\subseteq V\times V\) are comparisons between treatments in trials.
We write \(M\) for the total number of trials, labelled by the index $i$,  and \(N\) for the number of treatments, labelled by indices $j$ and $k$.
Two nodes are connected by an edge \((v_j,v_k)\in E\) if treatments \(j\) and \(k\) have been compared in at least one trial.
The treatments compared in a trial are called the arms of the trial. Panel (a) of 
Figure~\ref{fig:graph_examples} shows an example NMA with \(N=4\) treatments, (A, B, C, D), compared in $M=3$ trials: a three-arm trial comparing A, B and C (trial 1), a two-arm trial comparing A and D (trial 2), and a two-arm trial comparing B and C (trial 3). 
Treatment pairs (A,B), (A,C) and (A,D) are each compared in one trial, while B and C are compared in two. 

Alternatively, we can represent NMA as a bipartite graph, $G_{\top\perp}=(U,V,E_{\top\perp})$, where trials define a second type of node, \(U=\{u_1,\dots,u_M\}\), and edges connect nodes from different sets, $E_{\top\perp}\subseteq U\times V$.
Panel (b) of Figure \ref{fig:graph_examples} shows the bipartite graph of our example NMA. 
Here, edges represent the arms of a trial, connecting trial nodes to the treatments they compare.
Therefore, there is an edge \((u_i,v_j)\in E_{\top\perp}\) in the bipartite graph if trial \(i\) includes treatment \(j\). 
For example, trial node 1 connects to treatment nodes A, B and C. 
No treatment can appear more than once in a trial, meaning there are no multi-edges in the bipartite graph. 
To distinguish from the bipartite graph, we refer to the graph in panel (a) of Figure \ref{fig:graph_examples} as a unipartite graph.

Other systems represented as networks such as social relationships, transport infrastructure, and the world wide web are studied in the field of network science. \supercite{albert2002statistical, Newman2018} 
In network science much attention has been given to (i) investigating the typical structural properties of these networks, and (ii) understanding how these properties impact the behaviour of the system. 
Many real world networks have been found to share similar properties, for example short average distances (numbers of links) between pairs of nodes, and the presence of a small number of highly connected nodes or `hubs'. \supercite{watts1998collective, barabasi1999emergence} 
These properties have an important effect on a variety of phenomena including, but not limited to, the spread of disease through a population, the vulnerability or resilience of infrastructure like the internet or power grid, the flow of traffic, and the formation of opinions across a community. \supercite{Newman2018}

In NMA, it is generally accepted that the structure of the network will have an impact on the analysis,\supercite{salanti2008evaluation} and authors are therefore required to present the (unipartite) network plot alongside their results.\supercite{Hutton:2015}
However, our understanding of the types of structures encountered in NMA networks (topic (i) above), and precisely how the structure influences the NMA (topic (ii)), remains limited.
In this paper we address the first, establishing structural properties that are characteristic of real NMA networks. 
This lays the groundwork for future research into how these properties affect the NMA.
Another motivation of this work is to inform realistic simulation scenarios for evaluating new methods and models.

A handful of papers have previously investigated the structure of NMA networks. Salanti et al. \supercite{Salanti:2008b} studied 18 NMA networks published up to 2007.
They noted the frequent occurrence of star-like structures where one treatment acts as a hub that is compared to all (or nearly all) others.
They also highlighted variation in the asymmetry of networks, that is, the extent to which certain treatments or pairs of treatments appear in more trials than others. 
Tonin et al.\supercite{tonin2019description} studied 167 NMAs published up to 2017 and reported the typical values (mean, median, standard deviation and interquartile range) of several network metrics. 
By investigating the correlation between metrics, and their interpretation for NMA, they recommended several metrics that should be reported alongside the network plot.
In a series of review articles, \supercite{nikolakopoulou2014characteristics, petropoulou2017bibliographic, zarin2017characteristics, papakonstantinou2020network, veroniki2021reporting} in which a database of NMAs was updated (most recently up to 2018), authors reported basic characteristics of the networks such as the size, sample size and proportion of star networks. 
In a subset of 213 of these networks published up to 2015, Papakonstantinou et al.  \supercite{papakonstantinou2020network} found that most evidence in NMAs comes from indirect evidence, with the highest contributions typically coming from  comparisons via one intermediate node.

Despite these contributions, many properties that are known to be important for the study of other networked systems have not yet been examined in NMA. 
One notable example is the degree distribution, which describes how the number of connections attached to each node is distributed across the network. 
The degree distribution is a defining characteristic of network structure and has been studied extensively in network science, both theoretically and in applications to many real world systems, \supercite{barabasi1999emergence, Newman:2001a, Newman:2001c, Krapivsky:2001, Lee:2024} but not yet for NMA. 
The distributions of other network metrics across NMAs, and how these metrics scale with network size, have also not been characterised.
Moreover, there has not yet been any investigation into the properties of bipartite NMA networks.
Compared with the unipartite representation, bipartite graphs capture different aspects of NMA structure, including the number of arms per trial and the number of trials involving each treatment, which we expect to reveal additional insights. \supercite{davies2026}

In this paper we investigate the unipartite and bipartite structure of a sample of 300 NMA networks published in 2023. 
We inspect their degree distributions, as well as the distributions and scaling properties of several network metrics that are commonly studied in network science.
To provide a reference point for this analysis, we compare the NMA networks to networks generated from a random `null' model.
The null model acts as a baseline for identifying which observed structural properties are explained by random allocation of trial arms under certain network constraints. 
Any departures from this baseline can guide the investigation of additional mechanisms and the development of more realistic generative models.
Finally, we compare the properties of our sample to an earlier database of NMA networks, and we investigate how network structure varies between different clinical areas.

\section{Dataset: Sample of 300 NMA networks}
\subsection{Search and extraction}

We performed a literature search of Embase and MEDLINE databases to obtain a sample of 300 NMA networks published in 2023.
We used the same search strategy as a series of previous reviews of NMAs, \supercite{nikolakopoulou2014characteristics, petropoulou2017bibliographic, zarin2017characteristics, papakonstantinou2020network, veroniki2021reporting} which was last performed in 2018. 
NMAs were eligible for inclusion if they compared at least four treatments and all trials were randomised controlled trials involving human participants.
Of the 1162 eligible networks, 777 reported sufficient data to reconstruct the network structure.
We extracted data for a random sample of 300 of these networks and uploaded the data to an existing database of NMAs. \supercite{nmadb-github} 
The full search strategy, inclusion criteria, and data extraction process are described in Appendix \ref{App:search}.

\subsection{Basic characteristics: number of treatments, trials and arms}
\label{sec:basic_char}

\begin{figure}[b]
    \centering
    \includegraphics[width=\linewidth]{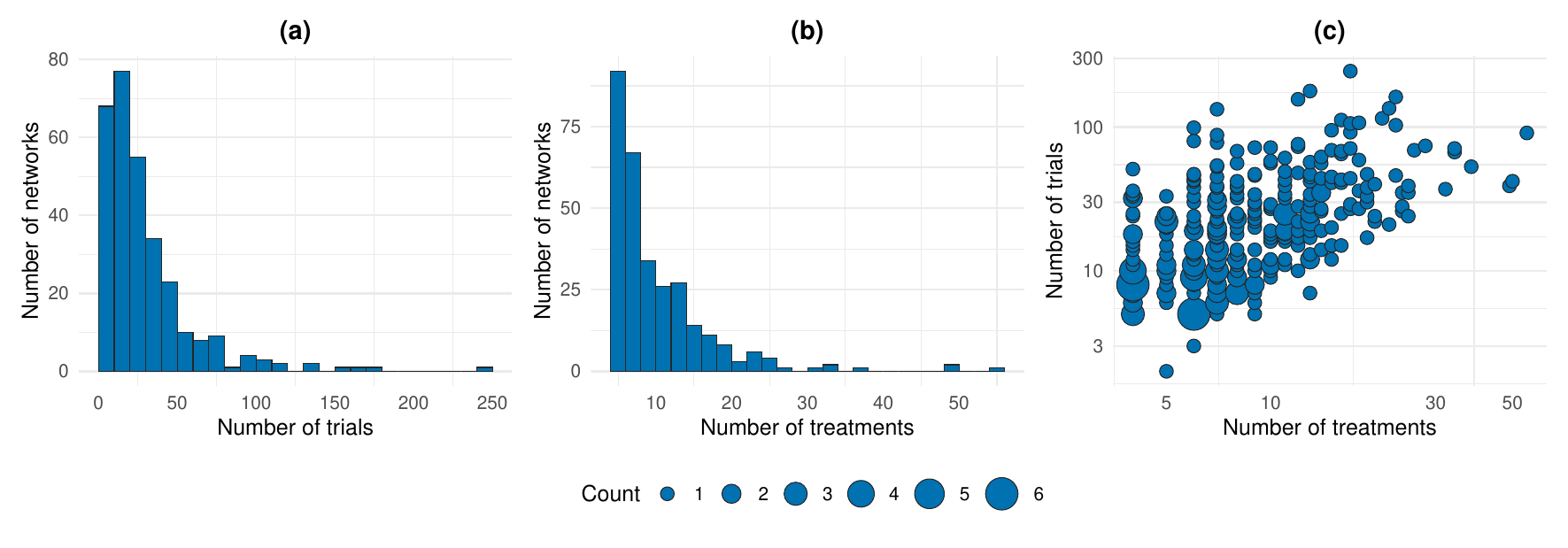}
    \caption{Panels (a) and (b) show the distributions across the sample of NMA networks of the numbers of trials (bin width 10) and treatments (bin width 2), respectively. The height of each bar gives the number of networks within the corresponding interval. Panel (c) shows the number of treatments against the number of trials on the log--log scale. Each point represents a distinct combination of these two values, and its size indicates the number of networks with that combination.}
    \label{fig:MN_plot}
    
\end{figure}

Panels (a) and (b) of Figure~\ref{fig:MN_plot} show the distributions of the number of trials and the number of treatments across the networks in our sample.
Both distributions are positively skewed with peaks on the left.
The distribution of the number of trials peaks between 10 to 19 trials, after which the frequency decreases as the number of trials increases. 
Two thirds of the networks have fewer than 30 trials and only 11 have  more than 100 trials, producing a long right tail extending up to the maximum number of 245 trials. For the number of treatments, most networks are relatively small and large networks are uncommon: 92\% of networks contain fewer than 20 treatments and only seven contain more than 30, with a maximum of 55 treatments in a single network. Panel (c) of Figure~\ref{fig:MN_plot} shows the relationship between the number of treatments and trials. The vertical bands of points in the scatter plot indicate that for a given number of treatments, there is a lot of variation in the number of trials. The plot shows an overall increasing trend, suggesting that networks with more trials tend to include more treatments.

\begin{figure}[h]
    \centering
    \includegraphics[width=\linewidth]{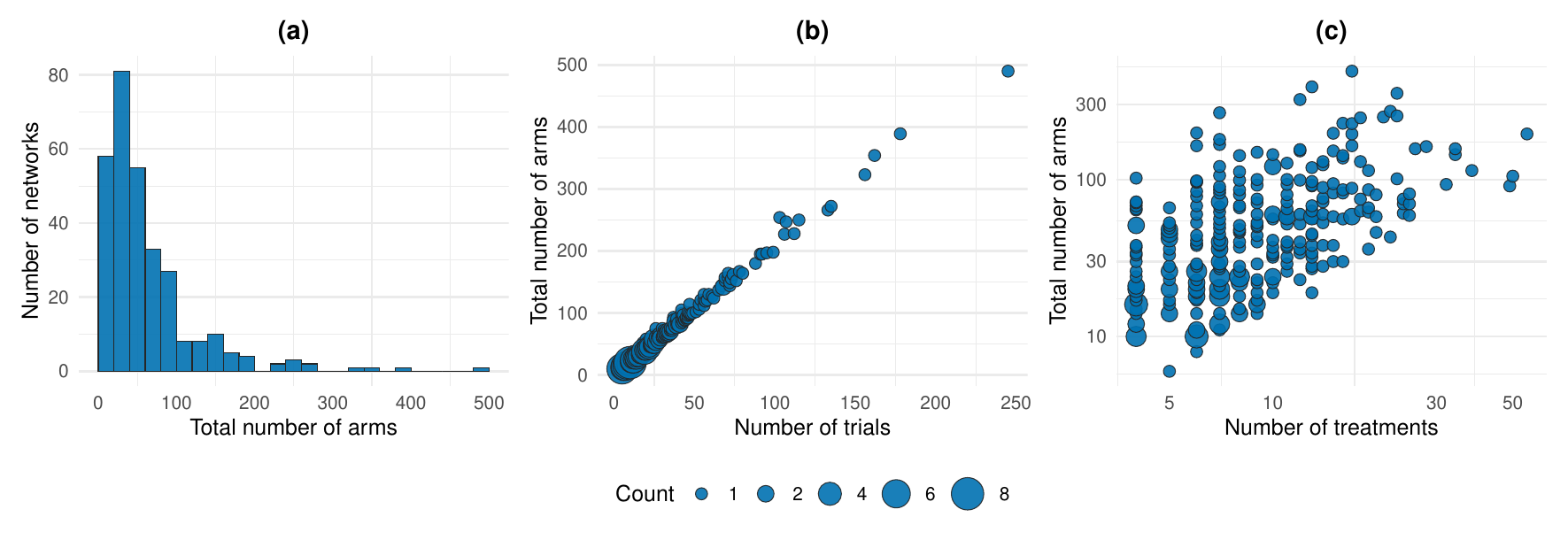}
    \caption{Panel (a) shows the distribution of total arms (edges in the bipartite graph) across networks in our sample (bin width 20). The height of each bar gives the number of networks within the corresponding interval. Panels (b) and (c) show the total number of arms against the number of trials and the number of treatments, respectively. Panel (c) is on a log--log scale. In both (b) and (c), each point represents a distinct combination of these two values, and its size indicates the number of networks with that combination.}
    \label{fig:S_plot}
    
\end{figure}

Panel~(a) of Figure~\ref{fig:S_plot} shows the distribution of the total number of arms across the NMAs in our sample.
The total number of arms in an NMA is equal to the number of edges in its bipartite graph.
The distribution is positively skewed, and shows a similar pattern to the distribution of the number of trials in Figure~\ref{fig:MN_plot}(a). 
As shown in panel~(b) of Figure~\ref{fig:S_plot}, there is a strong linear relationship between the number of trials and total number of arms (edges).
The gradient of 2.1 indicates an average of approximately two arms per trial.
As we will see later (Section~\ref{sec:degree}), this reflects the high proportion of two-arm trials across the sample. 
Panel~(c) shows how the total number of arms scales with the number of treatments in the network.
As expected, this is similar to the relationship between the number of trials and number of treatments shown in Figure~\ref{fig:MN_plot}~(c). 

\section{Structural properties of NMA networks}
\label{sec:main_metrics}
\subsection{Null model}
As a reference point for our sample of real NMAs, we define a random model of  bipartite network structure that preserves the basic characteristics described in the previous section.
The model takes as inputs the number of trials, $M$, the number of treatments, $N$, and the total number of arms, $S$.
This specifies the number of nodes in each of the two node sets, and the number of edges in the bipartite graph.
We use this as a null model to assess, given the same number of nodes and edges, how the structures of real NMA networks differ from those generated at random.

First, we sample $(M,N,S)$ from a fitted joint distribution based on the empirical dataset.
Then we generate random bipartite graphs using the Erd\H{o}s--R\'enyi model with a fixed number of edges.\supercite{erdds1959random} 
This is done by selecting the $S$ edges uniformly at random from the $MN$ possible trial--treatment pairs. 
Therefore, each trial--treatment pair has an equal probability $\frac{S}{MN}$ of appearing in the graph.

For a bipartite graph to represent a valid NMA network, it must satisfy the following criteria:  (i) the graph is connected (there is at least one path between every pair of nodes), (ii) each trial includes at least two treatments, i.e., the minimum degree of a trial node is 2, and (iii)  every treatment is included in at least one trial, i.e., the minimum degree of a treatment node is 1. 
A random graph generated from the Erd\H{o}s--R\'enyi model as above may not satisfy these constraints. Hence, each randomly generated graph is repeatedly rewired until either all constraints are fulfilled or a specified maximum number of attempts is reached. 
The algorithm for this process is described in Appendix~\ref{sec:null_simulation}.

We generated networks from our null model until we obtained a sample of 300 valid networks (the same size as our real sample). 
For each sampled tuple $(M,N,S)$, we first generated a random graph by allocating edges independently and uniformly at random. We then applied up to 50 targeted rewiring attempts to make the graph connected. If unsuccessful, we generated a new graph for the same tuple, $(M,N,S),$ by resampling the edges. We repeated this procedure for up to 10 independently generated graphs for each sampled $(M,N,S)$. In the course of generating 300 valid NMA networks, we rejected 78 tuples that failed to produce a connected network.
In Appendix~\ref{sec:compare_null_model}, we verify that the simulated networks successfully reproduce the empirical distributions and relationships between the variables $M$, $N$ and $S$. 

In the following sections, we investigate other structural properties of the networks in our real dataset and compare them with the networks generated by the null model. 
A summary box of the key take-home messages from this analysis is provided after Section \ref{sec:path-length}.
Henceforth, we refer to the sample of real NMAs as the empirical sample and the sample generated by the null model as the simulated sample.

\subsection{Stars, trees and loops}\label{sec:stars-trees-loops}
\begin{figure}[H]
\centering

\begin{subfigure}[b]{0.3\textwidth}
\centering
\begin{tikzpicture}[
    every node/.style={circle, draw, minimum size=6mm, inner sep=0pt},
    thick
]
  \node (A) at (0,0) {A};
  \node (B) at (-1,-1) {B};
  \node (C) at (1,-1) {C};
  \node (D) at (-1,1) {D};
  \node (E) at (1,1) {E};

  \draw (A)--(B);
  \draw (A)--(C);
  \draw (A)--(D);
  \draw (B)--(C);
  \draw (C)--(E);
\end{tikzpicture}
\caption{Looped}
\end{subfigure}
\hfill
\begin{subfigure}[b]{0.3\textwidth}
\centering
\begin{tikzpicture}[
    every node/.style={circle, draw, minimum size=6mm, inner sep=0pt},
    thick
]
  \node (A) at (0,0) {A};
  \node (B) at (-1,-1) {B};
  \node (C) at (1,-1) {C};
  \node (D) at (-1,1) {D};
  \node (E) at (1,1) {E};

  \draw (A)--(B);
  \draw (A)--(C);
  \draw (A)--(D);
  \draw (A)--(E);
\end{tikzpicture}
\caption{Star}
\end{subfigure}
\hfill
\begin{subfigure}[b]{0.3\textwidth}
\centering
\begin{tikzpicture}[
    every node/.style={circle, draw, minimum size=6mm, inner sep=0pt},
    thick
]
  \node (A) at (0,0) {A};
  \node (B) at (-1,-1) {B};
  \node (C) at (1,-1) {C};
  \node (D) at (-1,1) {D};
  \node (E) at (1,1) {E};

  \draw (A)--(B);
  \draw (A)--(C);
  \draw (A)--(D);
  \draw (C)--(E);
\end{tikzpicture}
\caption{Non-star tree}
\end{subfigure}
\caption{Examples of three structural classes of NMA networks. Each circle represents a treatment node, labelled \(A\)–\(E\). Edges  represent direct comparisons. }
\label{fig:network_types}
\end{figure}
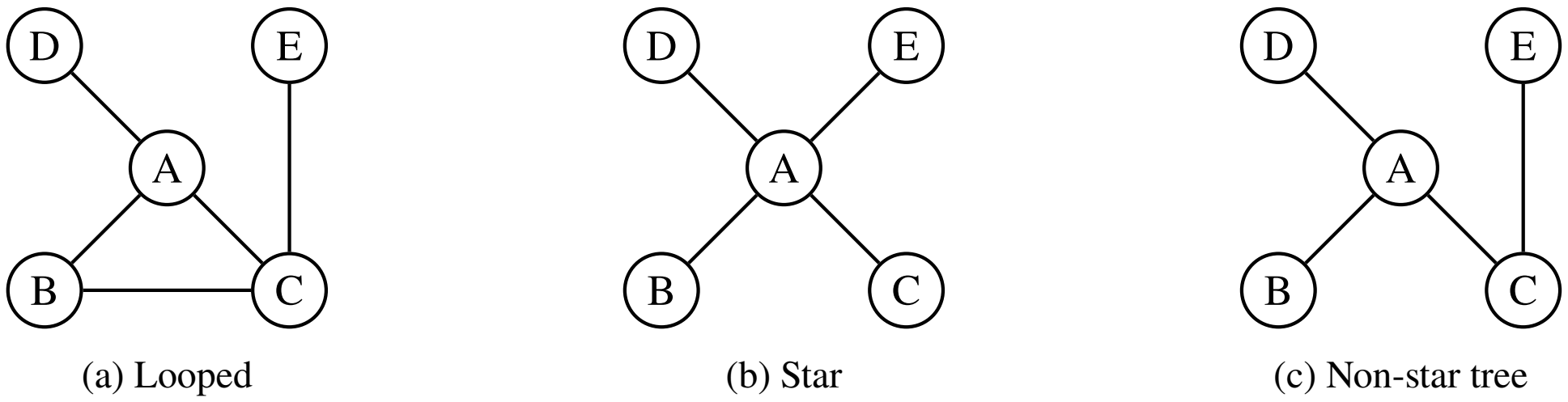

Consider the representation of NMAs as unipartite networks whose nodes correspond to treatments. A loop (or cycle) occurs when a treatment can be connected back to itself through a sequence of direct comparisons with other treatments. 
We call a network containing at least one loop a looped network. 
For example, panel (a) of Figure~\ref{fig:network_types} shows a looped network containing a single loop formed by treatments A, B and C.
If a connected network contains no loop, it is called a tree. For a connected network with $N$ treatments, this condition is equivalent to having exactly $(N-1)$ distinct treatment comparisons. In a tree, there is a unique path between each pair of treatments. Panels~(b) and (c) show examples of tree networks.
A star is a special case of a tree network: it contains one central treatment that is directly compared with every other treatment, while the remaining treatments are peripheral and have no other direct comparisons.  Panel~(b) shows a star network in which treatment A serves as the common comparator for treatments B,C D, and E. 
We refer to a tree that does not have a single treatment connected to every other treatment as a non-star tree. Panel~(c) shows such a network: treatment A is compared with B, C and D, while treatment C provides the only connection between A and E.

Among the 300 NMA networks in our empirical sample, 241 (80\%) had loops, 37 (12\%) were star networks and 22 (7\%) were non-star trees. In comparison, almost all networks sampled from the null model were looped, with only 6 non-star tree networks and no stars. 

\subsubsection{Inconsistency degrees of freedom}

In NMA, variability between trials shows up as heterogeneity, which measures variation between comparisons of the same two treatments, and as inconsistency, which captures differences between direct and indirect evidence.
To detect heterogeneity requires repeated comparisons of the same two treatments, whereas assessing inconsistency requires the presence of loops. 
The inconsistency degrees of freedom measures the number of independent loops in the network, accounting for multi-arm trials (where loops are consistent by definition).
This captures the ability of the network to detect inconsistency; the higher the degrees of freedom, the more opportunities to detect.
White et al.\supercite{white2012consistency} define inconsistency between trials with different designs (i.e., trials that compare different combinations of treatments).
They define the inconsistency degrees of freedom as
$
df^{inc}=\sum_{d=1}^{D} (n_d-1)-(N-1),
$
where $D$ is the number of distinct trial designs, $n_d$ is the number of treatments in design $d$, and $N$ is the total number of treatments in the network. 
The empirical networks had a median (IQR width) of 3 (6) inconsistency degrees of freedom, compared with 12 (21) in the null networks. 
Therefore, NMA networks have fewer opportunities to detect inconsistency compared with networks generated at random.

\subsection{Degree distributions}

\label{sec:degree}
The degree of a node is defined as the number of edges incident on it. In a unipartite NMA graph, the degree of a treatment node is the number of other treatments with which it has been directly compared. 
Consider the unipartite graph in Figure~\ref{fig:graph_examples}(a); here, treatment $A$ is directly compared with three other treatments, so its degree is 3, while the degree of treatments $B$ and $C$ is 2, and the degree of treatment $D$ is 1. In a bipartite graph representation, there are two types of node degree: the degree of a trial node is the number of treatments (arms) compared in that trial, while the degree of a treatment node is the number of trials in which that treatment is included. In Figure~\ref{fig:graph_examples}(b), trial 1 compares three treatments (A, B, and C), so its degree is 3. Trials 2 and 3 each evaluate two treatments, so their degrees are both 2. On the treatment side, A, B, and C each appear in two trials, so their degrees are 2. Treatment D appears in only one trial, so it has a degree of 1.

The degree distribution specifies the fraction of nodes with each degree: we define $\pi(k)$ to be the proportion of nodes in a given set (say the set of treatment nodes) whose degree is equal to $k$. For example, for the treatment nodes shown in Figure~\ref{fig:graph_examples}(b), there is one node with degree 1 and three nodes with degree 2, so $\pi(1)=1/4, \pi(2)=3/4$, and $\pi(k)=0$ for all $k>2$. 

\begin{figure}[h]
    \centering
    \includegraphics[width=\linewidth]{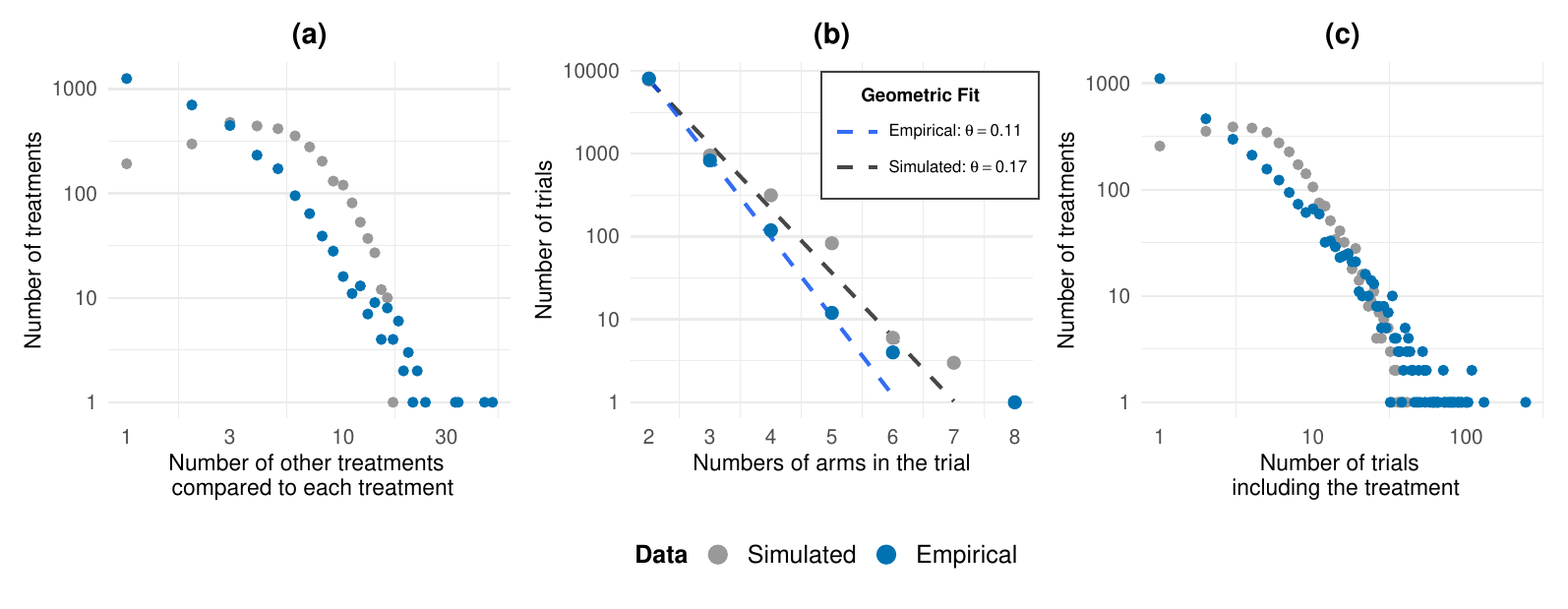}
    \caption{Degree distributions for empirical networks and networks simulated from null model. Panel (a) shows the distribution of treatment degrees in the unipartite representation (the number of other treatments compared to each treatment). Panel (b) shows the distribution of trial degrees in the bipartite representation (the number of arms in each trial). Panel (c) shows the distribution of treatment degrees in the bipartite representation (the number of trials per treatment). The y-axes in all panels are on the log scale, the x-axis is on the log scale in  (a) and (c).    }
    \label{fig:deg_comparison}
\end{figure}

By treating a collection of networks (the collection of 300 real NMAs or the 300 networks simulated from the null model) as a single large disconnected graph, we obtain the distribution of node degrees across the collection.
Figure~\ref{fig:deg_comparison} shows these distributions for the three types of nodes: unipartite treatment nodes (panel (a)), bipartite trial nodes (panel (b)) and bipartite treatment nodes (panel (c)).
We discuss each of these in turn. 

\paragraph{Number of comparisons per treatment.} 

Panel (a) in Figure~\ref{fig:deg_comparison} shows the distribution of treatment degrees in the unipartite graphs. 
The empirical distribution shows a clear decreasing trend: most treatments are only compared with a few other treatments, while a few are involved in many comparisons.  
The horizontal line at the bottom of the plot is a finite-size effect, showing that large values for the number of comparisons typically appear only once across all networks (recall that the degree distribution is computed over an aggregate of 300 networks).
Excluding this statistical artifact, the right tail of the distribution declines approximately linearly on the log--log scale, consistent with a power law. A power-law degree distribution is a heavy-tailed distribution in which the frequency of large degree values decreases as a negative power of the degree, 
\begin{equation}\label{eq:power-law}
\pi(k) \propto k^{-\alpha},
\end{equation}
where $\alpha>0$ controls the rate of decay. 
This type of degree distribution has been widely observed in real-world networks such as the world wide web, actor collaborations and citations in scientific papers.\supercite{barabasi1999emergence, Newman:2001a}

The proportionality in Equation \eqref{eq:power-law} is approximate and holds mainly for large $k$, i.e., in the right tail of the distribution.\supercite{newman2009} We estimated the decay parameter $\alpha$ using likelihood maximisation, restricted
to node degrees exceeding some lower threshold, $k_{\min}$. 
In Appendix~\ref{sec:fit_power_law}, we investigate three methods for choosing this threshold: (i) minimising the Kolmogorov-Smirnov distance between the empirical and fitted tail distributions (which gives $k_{\min}=5$), (ii) using the median of the observed degrees ($k_{\min}=2$), and (iii) using the upper quartile of the observed degrees ($k_{\min}=3$). 
These produced maximum likelihood estimates of the decay parameter of $\hat{\alpha}=3.3$, 2.3 and 2.8, respectively. 
The corresponding fitted lines are shown in Figure~\ref{fig:power_fit}(a). 

In the NMA context, these results indicate a `hub–periphery' structure in which direct evidence does not uniformly distribute across treatments: most treatments belong to the periphery and have only a few direct comparisons, while a small number of treatments serve as highly connected comparators (hubs) within their networks.

The degree distribution of the networks simulated from the null model differs from the empirical degree distribution mainly at lower degrees: treatments of degree one or two account for only 16\% of all treatments in the simulated networks, compared with 63\% in the empirical set. Thus, NMA networks have a higher proportion of weakly connected treatments (peripheries) than would be expected by chance. 
For degrees greater than four, the frequency is higher in the simulated networks but exhibits a similar decay as in the empirical data.

\paragraph{Number of arms per trial.}
Panel (b) of Figure~\ref{fig:deg_comparison} shows the degree distribution of trial nodes in the bipartite graphs. It exhibits an approximately linear decrease on a semi-log scale, consistent with a geometric distribution.\supercite{johnson1997discrete}
As each trial is required to have at least two arms, 
we fitted a shifted geometric model,
\[
\pi(k) = (1-\theta)\theta^{k-2}, \qquad k=2,3,4,\ldots, \quad 0<\theta<1,
\]
where the parameter $\theta$ is the  retention ratio between probabilities at two consecutive degrees; hence, larger values of \(\theta\) correspond to slower decay. 
We estimated $\theta$ by maximum likelihood, obtaining $\hat{\theta}=0.11$. This implies a fast decay, with each additional treatment arm reducing the fitted probability to approximately 11\% of the previous value. The blue dashed line in Figure~\ref{fig:deg_comparison}(b) has slope $\log \hat{\theta}$ on the semi-log scale. The fitted model agrees well with the empirical data for $k<6$. For trials comparing larger numbers of treatments, the empirical distribution appears to have a heavier tail than the fitted geometric model. This is likely due to sparse finite-sample counts that become visually pronounced on the log-scale histogram.

The distribution of the number of arms per trial in the simulated sample also shows geometric decay, with a fitted value of $\hat{\theta}=0.17$, shown by the grey dashed line. 
This substantially exceeds the estimate of $0.11$ in the empirical networks, indicating a slower decay in the frequency of multi-arm trials.
Indeed, the simulated networks contain a slightly lower proportion of two-arm trials (85\% compared with 89\%) and relatively more multi-arm trials. This helps explain panel (a), because multi-arm trials create more direct treatment comparisons per trial and therefore more high-degree treatments in the unipartite networks.

\paragraph{Number of trials per treatment.} 
Panel (c) shows the distribution of treatment degrees in the bipartite graphs.
As in panel (a), the approximately linear decay on the log--log scale suggests a discrete power-law distribution. The horizontal lines at the bottom of the distribution are an artifact of the finite size of the dataset: treatments that are compared in a large number trials may only appear once or twice in our networks. 

To fit the power law, we used the same three methods as before to choose a lower threshold of $k_{\text{min}}$, followed by likelihood maximisation to estimate the decay parameter $\alpha$.
Kolmogorov-Smirnov distance minimisation yielded $k_{\text{min}}=22$ and $\hat\alpha = 3.0$, while truncation at the median degree gave $k_{\text{min}}=2$ and $\hat\alpha = 1.8$, and truncation at the upper quartile gave $k_{\text{min}}=6$ and $\hat\alpha = 2.2$. 
The power-law distribution suggests that NMA networks typically involve a small number of frequently studied treatments, while most treatments are included in only a few trials.

Referring to the grey points in panel (c), the simulated networks contain fewer treatments included in only one or two trials, at roughly one-fifth of the empirical frequency, but more treatments with degrees between 3 and 16. The empirical distribution has a longer tail than the simulated distribution. Overall, the null model distributes trial participation more evenly across treatments compared with the empirical networks.

\subsection{Edge multiplicity}
\label{sec:edge_multi}

We define the multiplicity of an edge $(v_j,v_k)$ in the unipartite graph as the number of trials that include both treatments $j$ and $k$. 
In other words, it is the number of repeated observations of the comparison $(j,k)$.
In the example shown in Figure~\ref{fig:graph_examples}, treatments B and C are included together in trials 1 and 3. Therefore, edge $BC$ has multiplicity 2, whereas all other edges have multiplicity 1.

\begin{figure}[h]
    \centering
    \includegraphics[width=\linewidth]{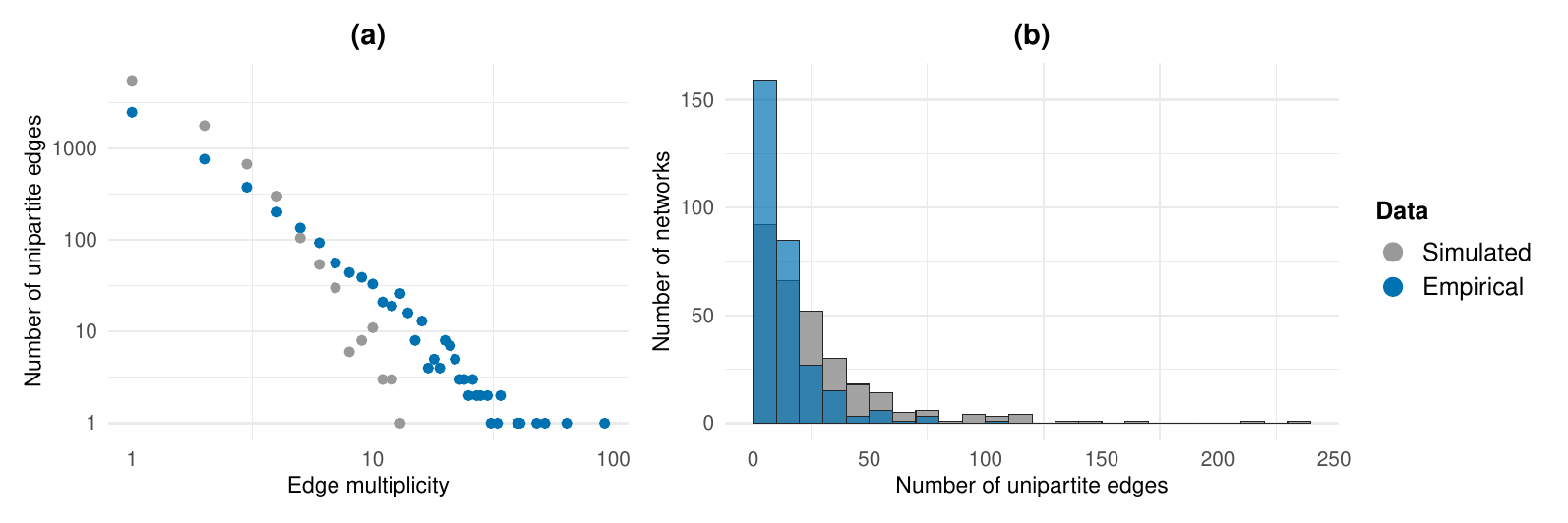}
    \caption{Comparison of unipartite edges in empirical and simulated networks. Panel (a) shows the distribution of edge multiplicity on the log--log scale. The y-axis gives the number of unipartite edges with each multiplicity across networks. Panel (b) shows the distribution of the total number of unipartite edges per network (bin width 10), where each unipartite edge represents a distinct treatment comparison.}
    \label{fig:edge_multi}
\end{figure}

Panel (a) of Figure~\ref{fig:edge_multi} shows the total number of unipartite edges of each multiplicity over all the empirical and simulated networks respectively, while panel (b) shows the distribution of the number of unipartite edges per network. 
In the empirical sample, the distribution of edge multiplicity 
exhibits an approximately linear decrease on a log--log scale.
Fitting a discrete power-law distribution using the methods described above yield parameters of $k_{\text{min}}=22, \hat\alpha = 4.1$ from  Kolmogorov-Smirnov distance minimisation,   $k_{\text{min}}=1, \hat\alpha = 2.0$ by taking $k_{\text{min}}$ to be the median degree, and  $k_{\text{min}}=3, \hat\alpha = 2.4$ by taking $k_{\text{min}}$ to be the upper quartile of degrees.

By comparison, simulated networks tend to have more unipartite edges but lower edge multiplicity. In panel (a), multiplicities are more concentrated at small values, with a maximum of 13 compared with 92 empirically. Given the similar distribution of the total number of bipartite edges (arms) per network in the two samples (Figure~\ref{fig:bi_deg_edge}), this indicates that empirical networks repeat comparisons between the same treatment pairs more often, whereas simulated networks spread them across more distinct pairs. This interpretation is further supported by panel (b), where only 53\% of simulated networks contain fewer than 20 unipartite edges, compared with 81\% of empirical networks.

\subsection{Density}

\subsubsection{Unipartite graph}
The edge density of a graph is defined as the ratio of the number of actual edges to the number of possible edges. In the unipartite representation of NMA, it measures the proportion of all treatment pairs that have been directly compared in at least one trial. Thus, for an NMA graph $G$ on $N$ treatments, we have
\begin{equation}
    \text{density}(G)=\frac{2 |E|}{N(N-1)},
    \label{eq:density}
\end{equation}
where $N(N-1)/2$ is the number of treatment pairs and $|E|$ denotes the number of edges, i.e., the number of treatment pairs that have been compared in at least one trial. 

\begin{figure}[h]
    \centering
    \includegraphics[width=\linewidth]{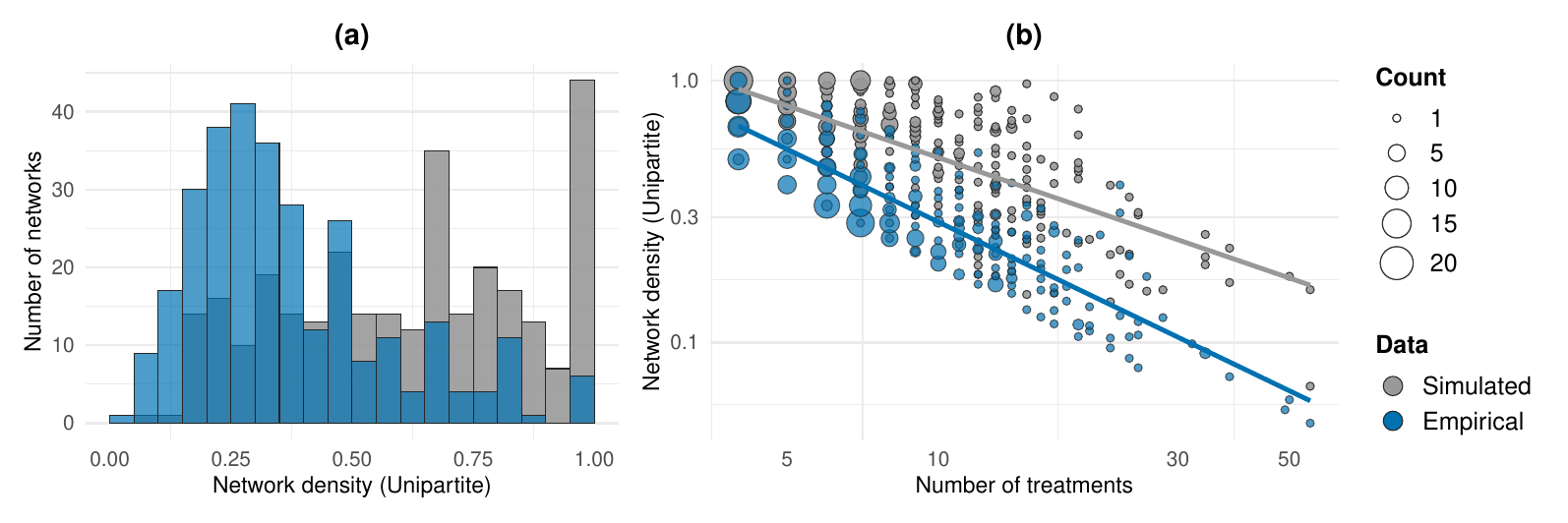}
    \caption{Comparison of unipartite network density between the empirical and sampled networks. Panel (a) shows the frequency distributions using a bin width of 0.05. Panel (b) shows network density against the number of treatments on the log–log scale. Each point represents a distinct combination of these two values, and its size indicates the number of networks with that combination.}
    \label{fig:density}
\end{figure}

Panel (a) of Figure~\ref{fig:density} shows the distribution of unipartite edge density across the empirical and simulated networks. 
Densities are clearly lower in the empirical sample: the mode is around $0.25$,
only 21\% of networks have densities above 0.50, and 
only six are fully connected (with density equal to 1, meaning that every treatment has been directly compared with every other treatment). 
In contrast, the simulated networks are generally denser, with a mean density of $0.62$ compared with $0.38$ in the empirical networks. They also contain  more fully connected networks, with 34 simulated networks having density 1 (which is, in fact, the modal density). The generation of denser networks by the null model is consistent with the larger number of distinct pairs of treatments compared directly and the lower edge multiplicity seen in Figure~\ref{fig:edge_multi}.

In panel (b) of Figure~\ref{fig:density}, we plot the unipartite edge density against the number of treatments $N$ on a log--log scale, for both empirical and simulated networks. 
The fitted linear regression indicates that doubling the number of treatments corresponds to an approximate halving of density in the empirical sample but a smaller reduction in the simulated sample. Recall that the degree of a node is the number of edges incident on it. Therefore, the sum of all node degrees is equal to $2|E|$, twice the number of edges, because each edge is counted once in the degree of each of its two endpoints. Hence, the mean node degree is $2|E|/N$, and it follows from Equation~\eqref{eq:density} that the density is equal to the mean degree divided by $(N-1)$. Consequently, if the mean node degree were to remain constant, independent of network size, then the density would be inversely proportional to $N-1$, which is approximately the same as $N$, the network size. Thus, 
the approximately inverse relationship between density and network size observed in the empirical networks suggests that empirical mean degree remains roughly constant, whereas the slower decline in density in the simulated networks suggests that mean degree increases with network size.

\subsubsection{Bipartite graph}
The density of a bipartite graph $G_{\top\perp}$ representing an NMA comprising $M$ trials and $N$ treatments is defined as
\begin{equation}
    \text{density}(G_{\top\perp})=\frac{S}{M N}, 
    \label{eq:bi_den}
\end{equation}
where $S=|E_{\top\perp}|$ is the total number of edges (arms) in the network and $MN$ is the number of edges that would exist if every trial included each treatment.

\begin{figure}[h]
    \centering
    \includegraphics[width=\linewidth]{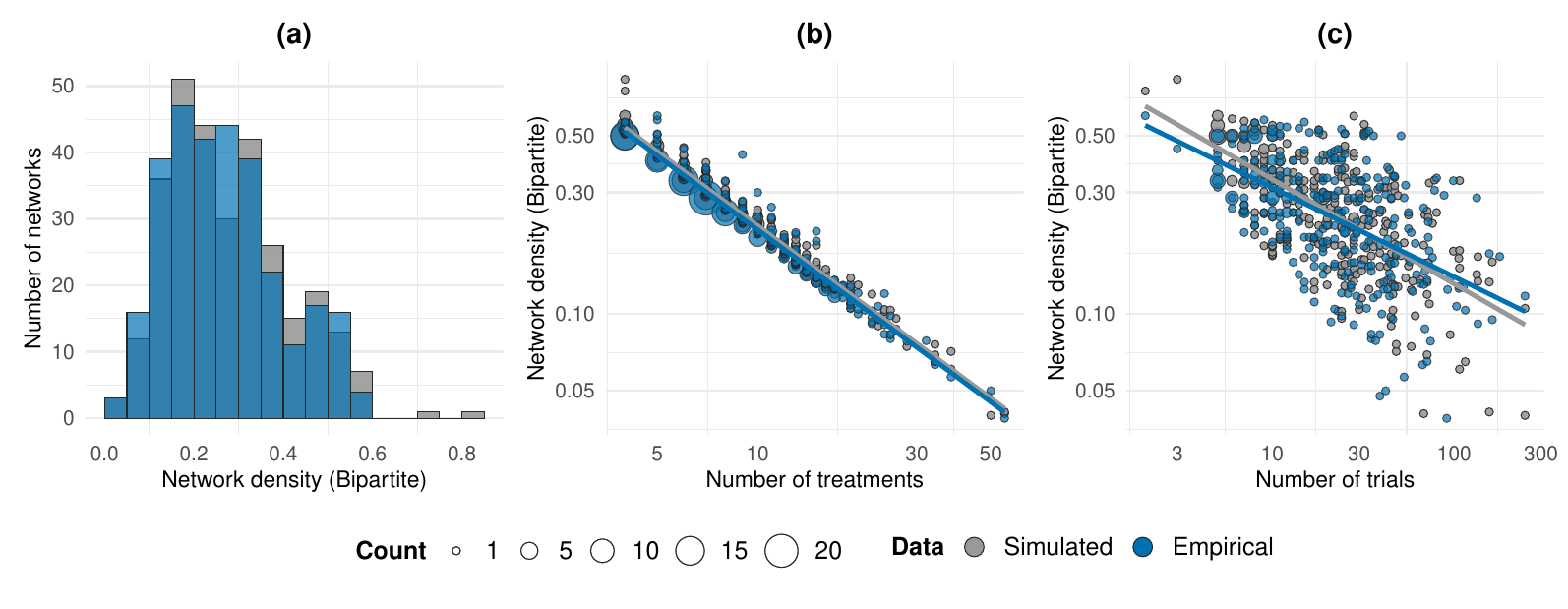}
    \caption{Comparison of bipartite density between empirical and sampled networks. Panel
(a) shows the frequency distributions using a bin width of 0.05. Panels (b) and (c) show density
against the number of treatments and trials, respectively, on log-log scale. In panels (b) and (c), each data point represents a distinct combination of the two values, and its size indicates the number of networks with that combination.}
    \label{fig:bi_density}
\end{figure}

Panel (a) of Figure~\ref{fig:bi_density} shows histograms of the edge density in both the empirical and simulated networks, while panels (b) and (c) plot the density against the numbers of treatments and trials respectively, on a log--log scale.
The plots in all three panels show that simulated (grey) networks  closely follow the empirical (blue) pattern. This is expected as the null model jointly samples $M$, $N$ and $S$ from their joint empirical distribution and therefore reproduces the bipartite density.

Panel (a) shows that most networks have densities between $0.1$ and $0.4$, while densities above $0.5$ are uncommon. This indicates that in most empirical NMAs, individual trials include only a subset of the available treatments; indeed, most trials contain only two arms.
Panel (b) shows a clear negative linear relationship between the logarithms of bipartite density and the number of treatments; the fitted slope indicates that doubling the number of treatments approximately halves the edge density. Now, the sum of degrees of trial nodes is simply the total number of edges, $S$, as each edge is incident to exactly one trial node and one treatment node in the bipartite graph. As there are $M$ trial nodes, the mean degree of trial nodes is $S/M$. Hence, we see from Equation \eqref{eq:bi_den} that the density, $S/MN$, is equal to the mean degree of trial nodes, $S/M$, divided by the number of treatment nodes, $N$. Hence, the observed inverse proportionality between the density and the number of treatment nodes implies that the degree of trial nodes appears to be independent of the number of treatments. In contrast, a negative relationship is barely discernible in panel (c), and the absolute slope of the fitted line is much smaller, suggesting that the mean degree of treatment nodes, $S/N$, grows with the number of trials, $M$.

\subsection{Normalised degree irregularity}
Degree irregularity is a measure of asymmetry in the network, quantifying how unevenly direct evidence is distributed across treatments.  It is of particular interest because the level of irregularity has been found to have a systematic effect on estimated treatment rank probabilities in NMA. \supercite{Davies2021}

\subsubsection{Unipartite graph}
First, each edge is weighted by the number of trials directly comparing the corresponding treatment pair. 
The weighted degree of a treatment is then defined as the sum of its edge weights and denotes the total number of direct comparisons with that treatment. In Figure~\ref{fig:graph_examples}, treatment B is compared with treatment A in trial 1 and with treatment C in trials 1 and 3. Its weighted degree is therefore 3. Degree irregularity is defined as the variance of the weighted degrees across treatments:
\begin{equation}
 h^2 = \frac{1}{N}\sum_{j=1}^{N}
\left(k_j-\overline{k}\right)^2,
\end{equation}
where $k_j$ is the weighted degree of treatment $j$ and $\overline{k}= \frac{1}{N}\sum_{j=1}^{N}k_j$ the mean weighted degree of the treatment nodes.
It is customary to normalise the variance defined above by the squared mean weighted degree to give $h^2/\bar{k}^2$. This normalised quantity is called the squared coefficient of variation, and is more suitable when comparing networks with different sizes or densities.

\begin{figure}[h]
    \centering
    \includegraphics[width=\linewidth]{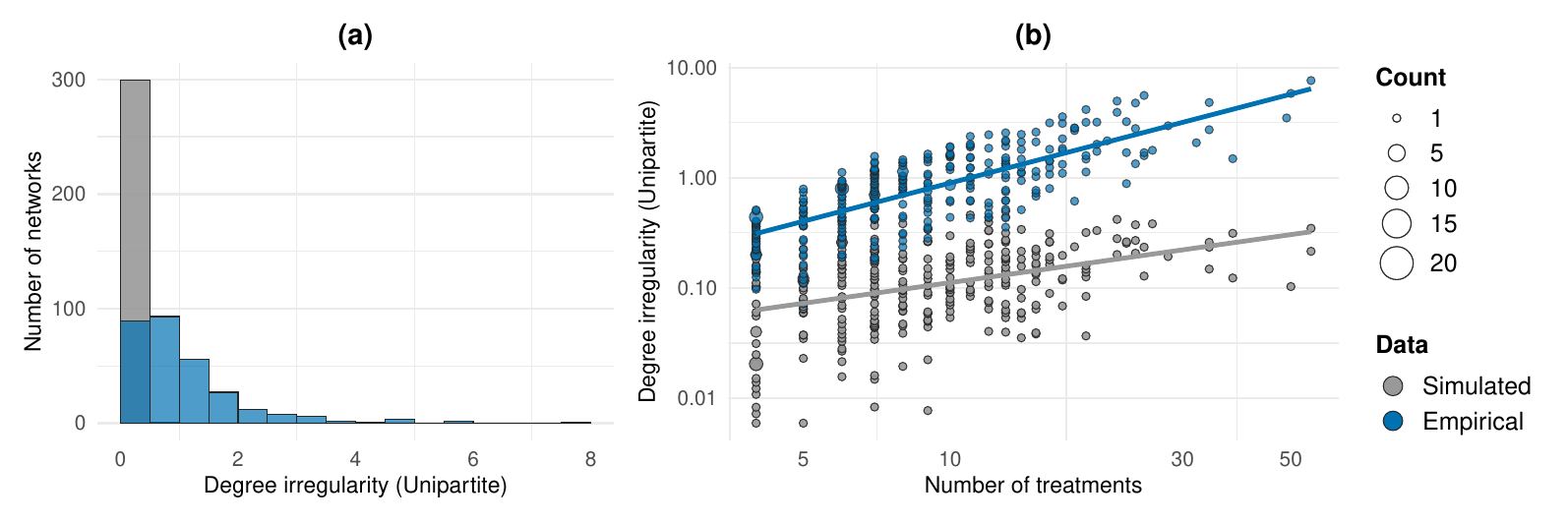}
    \caption{Comparison of (normalised) unipartite degree irregularity between empirical and sampled networks. Panel (a) shows the frequency distributions using a bin width of 0.5. Panel (b) shows normalised degree irregularity against the number of treatments on a log-log scale. Here, each data point represents a distinct combination of the two values, and its size indicates the number of networks with that combination.}
    \label{fig:irr}
\end{figure}

Figure~\ref{fig:irr} shows the distribution of normalised unipartite degree irregularity in the empirical and simulated networks,
and how they scale with the number of treatments. It is apparent that irregularity is much higher in the empirical networks.
Nearly 40\% of the empirical networks have irregularity greater than 1, meaning that the standard deviation of weighted degrees is larger than their mean. The maximum irregularity is 8.8, corresponding to a standard deviation that is almost three times the mean.
In contrast, simulated networks have much lower irregularity, with almost all values below 0.5.
This indicates that random edge allocation leads to a more even distribution of direct comparisons across treatments compared with empirical NMAs, where some treatments are involved in substantially more direct comparisons than others. This is consistent with the hub--periphery structure suggested by the power-law unipartite degree distribution in Section~\ref{sec:degree}.
The positive slope of the fitted line in Figure~\ref{fig:irr}(b) indicates that networks with more treatments generally have higher irregularity.

\subsubsection{Bipartite graph}
In the bipartite graph, edges and degrees are unweighted. 
We observed in Section \ref{sec:degree} that the degrees of trial nodes are small, with the vast majority of trials having only two arms. 
Consequently, trial-degree irregularity is low and does not grow with the number of treatments or trials (Appendix Figure~\ref{fig:bi_irr_trial}).
Treatment-degree irregularity is high and behaves similarly to unipartite degree irregularity (Appendix Figure~\ref{fig:bi_irr_treat}).

\subsection{Degree assortativity}

\subsubsection{Unipartite graph}
Degree assortativity measures whether treatments with similar degrees are more likely to be compared with each other than random chance would suggest.\supercite{newman2002assortative,newman2003mixing}  For each edge, we record the degrees of its two endpoint treatments, counting both possible orderings. Collecting the first and second entries across all such pairs gives two vectors, $\mathbf{k}_1$ and $\mathbf{k}_2$, each of length $2|E|$, twice the number of edges. Degree assortativity is then defined as the Pearson correlation between these two vectors:
\begin{equation}
    r=\operatorname{corr}(\bold{k}_1,\bold{k}_2).
\end{equation}
For example, the star-shaped NMA in Figure~\ref{fig:network_types} (b) with one central comparator of degree $4$ and four peripheral treatments of degree $1$ has endpoint-degree vectors $(4,4,4,4,1,1,1,1)$ and $(1,1,1,1,4,4,4,4)$. Hence, its assortativity is $r=-1$, which is the same as for any star network and is the most negative value possible.

\begin{figure}[h]
    \centering
    \includegraphics[width=\linewidth]{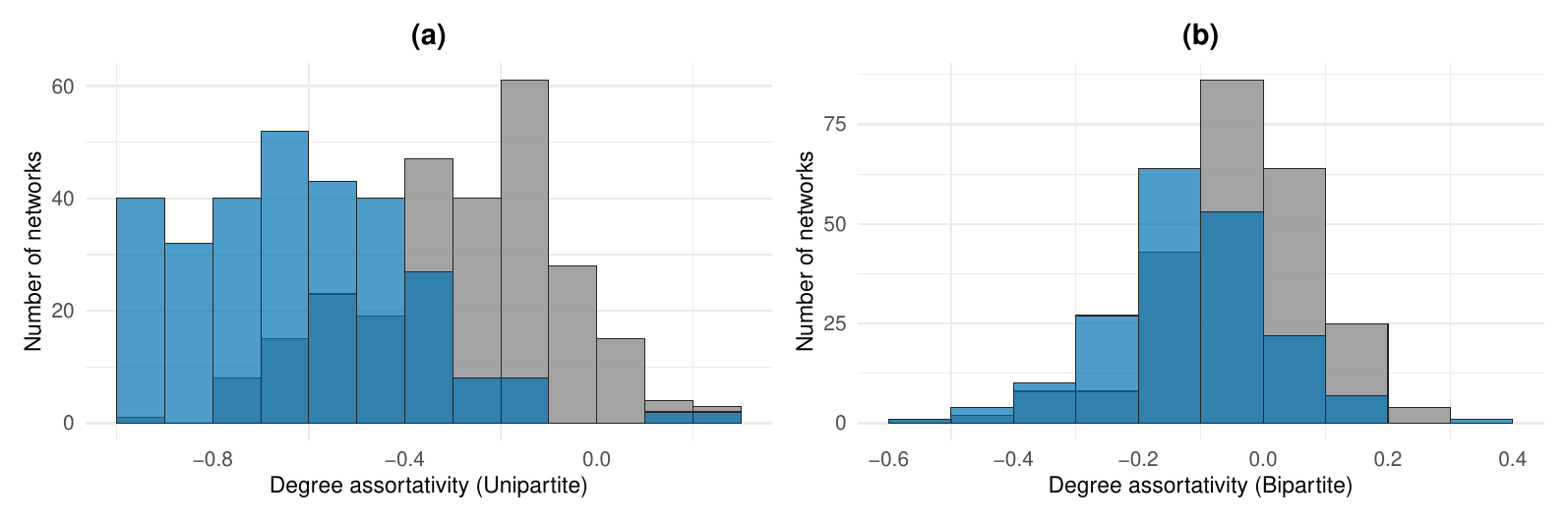}
    \caption{Comparison of (a) unipartite and (b) bipartite degree assortativity between empirical and sampled networks. Both frequency distributions use a bin width of 0.1.}
    \label{fig:assort}
\end{figure}

Figure~\ref{fig:assort}(a) shows the distribution of unipartite degree assortativity in empirical and simulated networks. Assortativity is undefined for fully connected networks because all treatments have the same degree, giving zero degree variance and hence a zero denominator in the correlation. This is the case for 6 empirical and 36 simulated networks which are not included in the plots. Among the remaining empirical networks, all but four have negative assortativity, with values concentrated between $-0.3$ and $-1$, suggesting a tendency towards star-like or hub--periphery structures where each high-degree treatment connects to many low-degree ones. 

Most of the simulated networks also have negative assortativity, which is somewhat surprising as Erd\H{o}s--R\'enyi random graphs have zero assortativity. But their assortativity is concentrated between $+0.1$ and $-0.4$ with a mean of ($-0.27$), closer to zero than the empirical mean of $-0.63$. The negative values may possibly be explained by the constraints enforced through rewiring to ensure valid NMA structures. 

Finally, we did not try to fit a linear relationship between degree assortativity and network size as there cannot be one: the metric is bounded between $-1$ and $1$, whereas network size is unbounded.

\subsubsection{Bipartite graph}
Let $\mathbf{k}^{\top}$ and $\mathbf{k}^{\perp}$ denote the vectors composed of the degrees of trial and treatment nodes at the two ends of each edge (arm). These are vectors of length equal to the number of edges, $S$. Bipartite degree assortativity is then defined as the Pearson correlation between them:
\begin{equation} r_B=\operatorname{corr}\!\left(\mathbf{k}^{\top},\mathbf{k}^{\perp}\right). 
\end{equation}

Figure~\ref{fig:assort}(b) shows the distribution of this quantity. Assortativity is undefined for 111 empirical and 59 simulated networks which have zero variation in trial degree (all trials have the same number of arms). 
In the remaining networks, assortativity concentrates close to zero in both empirical and simulated networks, but is slightly more negative in empirical networks (mean $=-0.12$) than in simulated ones (mean $=-0.04$). This may point to how trials are designed; smaller trials may be forced to concentrate only on the most promising treatments and well-established comparators, while trials with many treatment options may have more flexibility to also include more obscure treatments. This pattern is not seen in simulated networks, where the allocation is random.

\subsection{Clustering coefficient}
\subsubsection{Unipartite graph}

The clustering coefficient measures how often two treatments that have both been directly compared with the same third treatment have also been directly compared with each other. It is defined as
\begin{equation}
  C = \frac{3\times\text{number of triangles in the graph}}{\text{number of connected triples of nodes}} .
\end{equation}
A connected triple consists of three treatments in which one treatment is directly connected to the other two. Referring back to the example in Figure~\ref{fig:graph_examples}, treatment A has been directly compared with both B and D, so B-A-D forms a connected triple. However, B and D have not been compared directly, and so the triple does not form a triangle. Note that each triangle is counted as 3 connected triples; hence, $C$ lies between $0$ and $1$.

\begin{figure}[h]
    \centering
    \includegraphics[width=\linewidth]{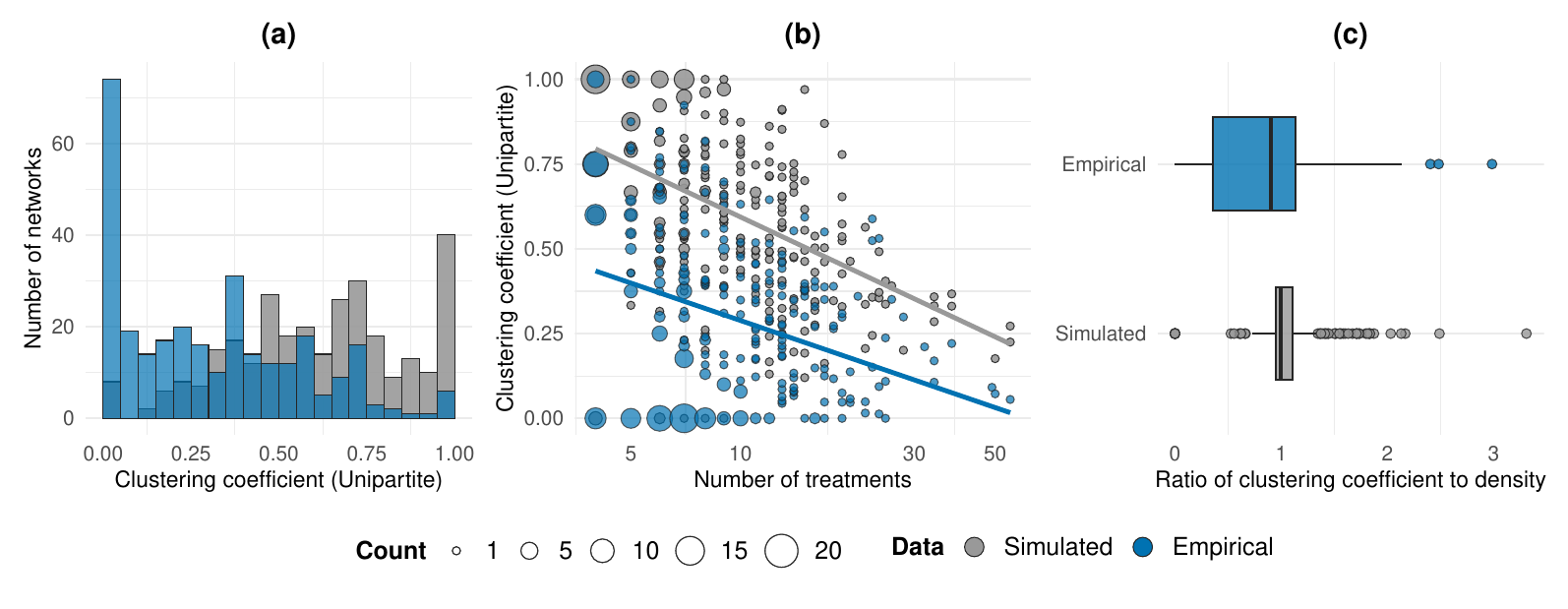}
    \caption{Comparison of unipartite clustering coefficient between the empirical and sampled networks. Panel
(a) shows the frequency distributions using a bin width of 0.05.  Panel (b) shows boxplot for ratio of clustering coefficient to density.}
    \label{fig:cluster_coef}
\end{figure}

The distributions of unipartite clustering coefficients is depicted in Figure~\ref{fig:cluster_coef}(a). Empirical networks have a pronounced point mass at zero, with 68 networks containing no closed treatment triples. Of these, 59 are tree-like networks which do not contain cycle, while the remainder only contain longer cycles involving more than three edges (e.g., rectangles).  At the other extreme, 6 empirical networks have a clustering coefficient of 1. All 6 are complete networks, in which every pair of treatments is directly compared, and each contains at most five treatments. Because the clustering coefficient is bounded between 0 and 1, we did not try to fit a linear relationship with network size.

In contrast, the pronounced point mass at zero is not observed in the simulated networks, which instead include substantially more networks with a clustering coefficient of 1. Their clustering coefficient is typically higher, with a mean of $0.6$, compared to $0.3$ for the empirical networks. This is consistent with the simulated networks containing fewer tree-like structures and a higher proportion of multi-arm trials (which necessarily introduce triangles). 

Figure~\ref{fig:cluster_coef}(b) assesses whether the difference in clustering can be explained by network density alone. The clustering coefficient can be interpreted as the probability that two nodes connected to the same third node are also directly connected; in an Erd\H{o}s--R\'enyi  random graph, the probability that any pair of nodes is connected is equal to the density. Hence, we expect that the ratio of clustering coefficient to density should be close to unity in the simulated networks. This is indeed what we observe. In contrast, the empirical ratios are more dispersed and typically lower, indicating fewer closed treatment triples than would be expected from density alone. This is consistent with more tree-like or hub-periphery structures.

\subsubsection{Bipartite graph}
Clustering in a bipartite graph is defined through squares (4-cycles) and measures how frequently two trials include the same pairs of treatments. As this provides similar information to edge multiplicity shown in Section \ref{sec:edge_multi}, we do not investigate this further.

\subsection{Average path length} \label{sec:path-length}
\subsubsection{Unipartite graph}
A path between two nodes $v_j$ and $v_k$ is a sequence of edges connecting them, and its length is the number of edges in that sequence. When multiple paths exist, the shortest path is the one with the minimum length. For example, in Figure~\ref{fig:graph_examples}(a), treatments C and D are connected by C-A-D and C-B-A-D, with lengths 2 and 3, respectively. Hence, their shortest-path distance, $d(v_j,v_k)$, is 2.

For an NMA with $N$ treatments, average path length (APL) is defined as the mean shortest-path distance over all pairs of treatments,
\begin{equation}
    \operatorname{APL}(G)
=
\frac{2}{N(N-1)} \sum_{ j, k} d(v_j,v_k). 
\label{eq:apl}
\end{equation}
It describes how easily treatments can be reached from one another through direct or indirect comparisons. A shortest path distance of one means that two treatments have been directly compared in a trial. A distance of two means that they are connected through one intermediate treatment, so their comparison relies on indirect evidence. Similarly, a distance of three means that two intermediate treatments are needed, and so on.

\begin{figure}[h]
    \centering
    \includegraphics[width=\linewidth]{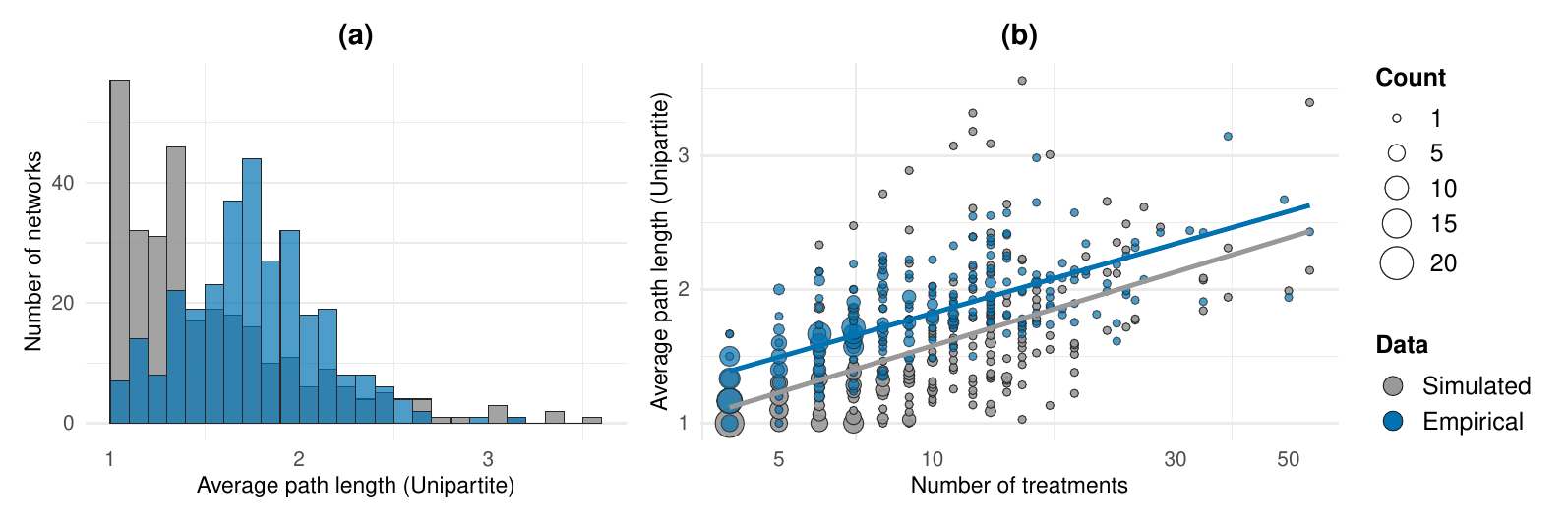}
    \caption{Comparison of unipartite average path length between empirical and sampled networks. Panel (a) shows the frequency distributions using a bin width of 0.1. Panel (b) shows average path length against the number of treatments on log-log scale. Each point represents a distinct combination of these two values, and its size indicates the number of networks with that combination.}
    \label{fig:apl}
\end{figure}

Figure~\ref{fig:apl}(a) shows the distribution of APL in the empirical and simulated networks. We notice that simulated APL values are typically lower. The minimum APL is 1, corresponding to a complete network in which every pair of treatments is directly compared. 
Most networks, both empirical and simulated, have APL values less than or equal to 2, suggesting that most pairs of treatments can be compared either directly or through one intermediary treatment. Panel (b) shows how APL scales with network size, $N$. The semi-log fitted line suggests that the APL grows very slowly, only logarithmically, with network size. The growth in APL is consistent with the decrease in density as network size increases; larger networks are generally sparser, so more treatment pairs require indirect comparisons. 

The lower APL of simulated networks is consistent with their higher density, a consequence of a greater proportion of treatment pairs being compared directly under random allocation.

\subsubsection{Bipartite graph}
Paths in bipartite NMA graphs can be between two trials, two treatments, or a trial and a treatment. Therefore, bipartite APL describes how easily trials and treatments can be reached from one another through the overall evidence structure.  We found that empirical networks generally had longer unipartite but shorter bipartite APLs than simulated networks (see Figure~\ref{fig:bi_apl} in Appendix~\ref{sec:complements_apl}). This reversal is largely explained by their higher edge multiplicities shown in Section~\ref{sec:edge_multi}. For example, five trials comparing the same treatment pair correspond to one edge in the unipartite graph but five trial nodes in the bipartite graph, introducing additional short bipartite paths. Thus, bipartite APL largely reflects repeated comparisons and adds limited information beyond the unipartite measure, so we excluded it from the main analysis.

\begin{nmasummary}

\summaryheading{Stars, trees and loops}
\begin{summarylist}
    \item NMA networks contain more trees, particularly stars,
    than expected under the random null model.
    \item NMA networks have lower inconsistency degrees of freedom compared with random networks, and therefore fewer opportunities to detect inconsistency. 
\end{summarylist}

\summaryheading{Degree distributions}
\begin{summarylist}
    \item \textit{Unipartite:} Most treatments have few direct
    comparisons, while a small number act as highly connected hubs. Weakly connected treatments are more common than expected by chance.
    \item \textit{Bipartite -- trials:} Two-arm trials are more common and multi-arm trials less common than under the null model.
    \item \textit{Bipartite -- treatments:} Most treatments appear in few trials, while a small number appear in many. The null model distributes trials more evenly across treatments.    
\end{summarylist}

\summaryheading{Edge multiplicity:} 
\begin{summarylist}
    \item The same treatment pairs are compared repeatedly, resulting in fewer distinct direct comparisons than under the null model.
\end{summarylist}

\summaryheading{Density}
\begin{summarylist}
    \item Unipartite NMA networks are less dense than random networks under the null model, and density decreases as network size increases.
    \item The mean degree of treatment nodes remains constant with network size in unipartite networks, but increases with the number of trials in bipartite networks.
\end{summarylist}

\summaryheading{Degree irregularity}
\begin{summarylist}
    \item Direct evidence is distributed more unevenly across
    treatments than under the null model.
    \item Degree irregularity appears to increase with network size.
\end{summarylist}

\summaryheading{Degree assortativity}
\begin{summarylist}
    \item NMA networks have stronger negative degree assortativity than under the null model, in both unipartite and bipartite representations.
    \item Highly connected treatments tend to be linked to
    less-connected treatments.
    \item Less frequently studied treatments tend to appear in
    larger trials, while smaller trials tend to include
    more frequently studied treatments.
\end{summarylist}

\summaryheading{Average path length}
\begin{summarylist}
    \item NMA networks have longer average path lengths than
    random networks under the null model.
    \item Average path length increases with the number of
    treatments.
\end{summarylist}
\end{nmasummary}

\subsection{Network structure by clinical topic}

\begin{figure}[h]
    \centering
    \includegraphics[width=\linewidth]{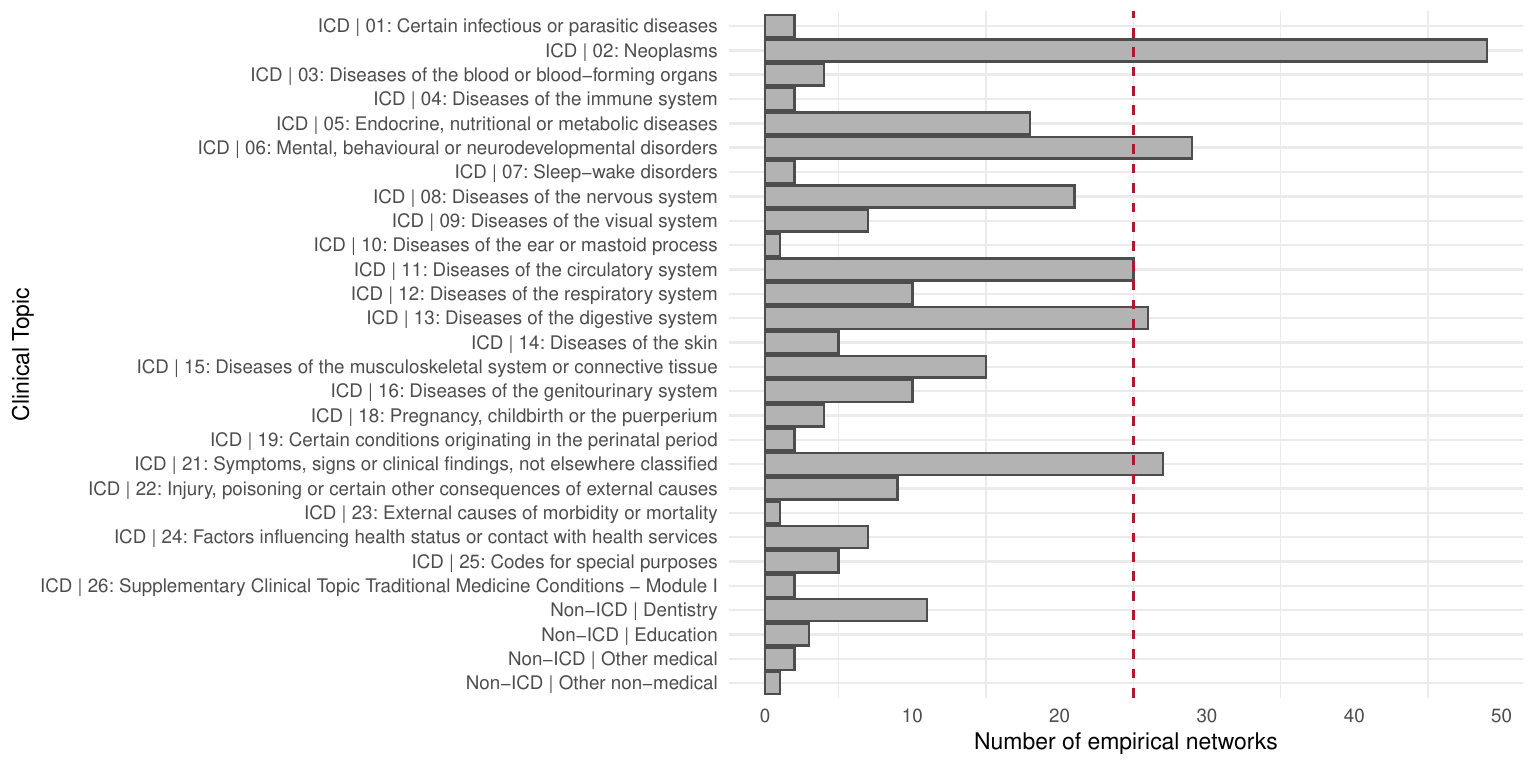}
    \caption{Histogram of the number of NMA networks in our sample that fall within different clinical topics. The first 26 categories correspond to the ICD-11 Classification groups. The vertical dashed line at 25 indicates our threshold for inclusion in the comparative analysis.}
    \label{fig:icd_hist}
\end{figure}

We classified the NMAs according to their clinical topic (e.g. the condition the interventions were aiming to treat or prevent) using the highest-level categories of the International Classification of Diseases, 11th Revision (ICD-11\supercite{ICD-11}). Non-medical topics were categorised into dentistry, education, and other. Figure~\ref{fig:icd_hist} shows the number of networks assigned to each category. To see if network structures varied by topic, we investigated the properties of networks in categories containing at least 25 NMAs, these were: Neoplasms (49 networks), Mental, behavioural or neurodevelopmental disorders (we will refer to this as `Mental Health' for short; 29 networks), Diseases of the circulatory system (`Circulation'; 25 networks), Diseases of the digestive system (`Digestion'; 26 networks), and Symptoms, signs or clinical findings, not elsewhere classified (`Symptoms'; 27 networks). The latter category mainly included NMAs of symptoms, symptom control, and functional outcomes, particularly pain and analgesia. Details of the selected categories are provided in Section~\ref{sec:subgroup_descrip} of the Appendix.

For each of the basic characteristics and structural network metrics discussed in Sections \ref{sec:stars-trees-loops}-\ref{sec:path-length}, we used Kruskal--Wallis tests~\supercite{kruskal1952use} to test for differences between networks across all five categories, and Wilcoxon rank-sum tests~\supercite{wilcoxon1945individual} to compare the networks in each category with the overall sample. To account for multiple testing, \(p\)-values were adjusted separately for the two sets of tests using the Benjamini--Hochberg procedure.\supercite{benjamini1995controlling} 

Table~\ref{tab:field_pval} in the Appendix reports the \(p\)-values from the tests and Table~\ref{tab:field_metrics_median_iqr} shows the corresponding medians and interquartile ranges (IQRs). Due to the relatively small sample size, we chose a significance level of 0.1 as a threshold for evidence of a distributional difference. Values corresponding to \(p<0.1\) are highlighted in bold in both tables. 

Across both sets of tests, Neoplasms exhibit the greatest differences compared with the other categories.
As shown in Figure~\ref{fig:field_network_size} in the Appendix, Neoplasm networks contain fewer trials [$\text{median (IQR)}=14(15)$ vs 22(27) overall], despite having relatively many treatments [9(8) vs 8(7)].  
Furthermore, the mean trial degree in the Neoplasms networks is more strongly concentrated around 2 (Appendix Figure~\ref{fig:field_mean_degree}), suggesting that these networks are more dominated by two-arm trials with fewer multi-arm trials than in other categories. Consistent with this, Neoplasms networks also have fewer trial arms overall (28 (33) vs  45 (46); Appendix Figure~\ref{fig:field_total_edge}(b)).
Therefore, evidence in these networks is spread across relatively many treatments but fewer trials and trial arms.
This contributes to lower mean degree of bipartite treatment nodes [2.86 (2.25) vs 4.78 (5.52)], lower unipartite density [0.29 (0.13) vs 0.33 (0.27)], lower clustering [0.09 (0.29) vs 0.28 (0.45)], and a longer average path length [1.90 (0.47) vs 1.74 (0.42)].
The corresponding distributions for these metrics show a pronounced concentration near zero for clustering and a shift towards longer path lengths (Appendix Figure~\ref{fig:field_clustering_apl}). We note however, that the Neoplasms group contains the highest number networks compared with the other clinical topics, so the greater number of detected differences may partly reflect greater statistical power.

\subsection{Previous NMA database}

Our sample of NMAs from 2023 was obtained by re-running a search used in a previous series of reviews. \supercite{nikolakopoulou2014characteristics, petropoulou2017bibliographic, zarin2017characteristics, papakonstantinou2020network, veroniki2021reporting}
From these reviews, we had access to a previous database of 1370 NMAs.
Of these, 303 had enough data available to reconstruct the network structure. 
These NMAs were published between 2000 and 2019, though the vast majority (91\%) were from 2008 to 2015.
To check the generalisability of our observations, and to look for any indication of changes in network structures over time, we compared the structural properties of our sample to those in the previous database.

Overall, most metrics show broadly similar distributional shapes in the previous database and the 2023 sample (Appendix~\ref{sec:old_compares}). Network size and degree irregularity are strongly right-skewed in both datasets, while clustering shows a pronounced point mass at zero, with the remaining values broadly distributed across the range. Density and average path length show broadly similar unimodal patterns, and degree assortativity shows substantial overlap between the two datasets. The degree distributions are also similar in overall shape (Figure~\ref{fig:deg_compare_old}), with treatment-degree frequencies decreasing with degree and trial degrees concentrated at small values. This suggests that the qualitative departures from the null observed in the 2023 sample are also present in the previous database.

Some systematic differences are nevertheless observed. Among the 303 networks in the previous database, 226 contained at least one loop, 71 were star-shaped, and six were non-star trees.
Compared with the previous database, the 2023 sample contains a higher proportion of looped networks and fewer tree-like (particularly star-shaped) structures, higher inconsistency degrees of freedom, a higher proportion of multi-arm trials, and greater trial- and treatment-degree irregularity. These differences are accompanied by lower unipartite and bipartite densities, slightly lower clustering, and longer average path lengths (Table~\ref{tab:metrics_median_iqr}). 
The higher prevalence of loops despite lower density is because the 2023 networks tend to have more treatments; this increases the number of possible loops while reducing the proportion of observed connections.

\begin{table}[htbp]
\centering
\begin{tabular}{c|ccc}
\hline
& & \textbf{2000-2019 database} & \textbf{2023 sample} \\
\hline

\multirow{2}{*}{\textbf{Network dimension}}
& Number of trials & $20\, (23.5)$ & $22\,(27)$ \\
& Number of treatments  & $6\, (4)$ & $8\,(7)$ \\
& Number of arms & $41\, (50)$ & $45\,(56)$ \\
\hline

\textbf{Inconsistency }
& Degrees of freedom & $2(6.5)$ & $3(6)$ \\
\hline

\multirow{2}{*}{\textbf{Density}}
& Unipartite & $0.42\,(0.29)$ & $0.33\,(0.27)$ \\
& Bipartite  & $0.33\,(0.18)$ & $0.26\,(0.17)$ \\
\hline

\multirow{1}{*}{\textbf{Degree irregularity}}
& Unipartite
& $0.58\,(0.64)$
& $0.80\,(0.92)$ \\
\hline

\multirow{2}{*}{\textbf{Degree assortativity}}
& Unipartite & $-0.69\,(0.39)$ & $-0.64\,(0.32)$ \\
& Bipartite  & $-0.10\,(0.15)$ & $-0.11\,(0.14)$ \\
\hline

\textbf{Clustering coefficient}
& Unipartite & $0.38\,(0.60)$ & $0.28\,(0.45)$ \\
\hline

\textbf{Average path length}
& Unipartite & $1.60\,(0.28)$ & $1.74\,(0.42)$ \\
\hline

\end{tabular}

\caption{Comparison of typical network metrics between the previous database (2000-2019) and the 2023 sample. Values are reported as median (interquartile range).}
\label{tab:metrics_median_iqr}
\end{table}

\section{Discussion}

In this study, we characterised the structural properties of 300 NMA networks published in 2023 and compared them with 300 random networks generated from a null model with the same distribution of the numbers of trials, treatments and arms. The null model acts a baseline for identifying which observed structural properties are explained by random allocation of trial arms under the specified network constraints. 
We compared degree distributions, degree irregularity, density, clustering coefficient, average path length, degree assortativity, the number of distinct comparisons, and edge multiplicity. 
We found that empirical NMA networks are not consistent with those generated at random.
Instead, we observed that treatment comparisons in NMA networks tend to concentrate on selected treatments and selected treatment pairs: a small number of treatments are highly connected, highly connected treatments tend to connect to treatments with few other connections, and the same treatment pairs are compared repeatedly. Consequently, empirical NMA networks contain fewer distinct comparisons and are less densely connected than we expect from random allocation of edges (trial arms). Together, these patterns indicate a hub--periphery structure, in which a small number of highly connected treatments act as hubs, while many other treatments have relatively few connections and are mainly connected to these hubs.

The hub--periphery structure indicated by these metrics is consistent with Salanti et al's observation \supercite{Salanti:2008b} of typical `star-like' networks in NMA. Similar structures are also commonly seen in many other real-world networks.
A potential mechanism for generating these structures is preferential attachment, \supercite{barabasi1999emergence} whereby already well-connected nodes are more likely to acquire further connections. 
In NMA, this mechanism may correspond to treatments  such as placebo or standard care being repeatedly selected as comparators in trials. 
Future work could investigate this further, for example identifying which treatments become hubs and how these structures develop over time.

The relatively short average path lengths we observed in the empirical networks (centred around 1.7) may be related to  Papakonstantinou et al.’s finding \supercite{papakonstantinou2020network} that most of the information in NMA comes from indirect paths of length two.
Our analysis suggests that this dependence may be due to the fact that paths of this length are, on average, the most `direct' evidence available for a given pair of treatments. 
In other words, two treatments selected at random will likely not have been compared directly in a trial but will probably have both been compared to a common third treatment. 
Therefore, a typical treatment comparison requires a path of at least length two.
Since shorter paths have lower variance (and therefore higher weight) than longer paths, this will mean these paths have larger contributions on average.

Compared with networks generated from the null model, real NMA networks involve more repeated comparisons and fewer loops. Similarly, the inconsistency degrees of freedom, which effectively measures the number of independent loops in the network, is also much lower in the empirical sample. 
Heterogeneity is defined as the variance between multiple observations of the same pair of treatments, while inconsistency reflects differences between direct and indirect evidence around loops. 
Therefore, our observations suggest that between-trial variability that is detected as inconsistency in networks from the null model might instead show up as heterogeneity in empirical NMA networks. 
This points to a direction for future work, investigating the impact of network structure on the detection of heterogeneity and inconsistency. 

In investigating how the network metrics scale with the number of treatments, we observed that larger NMA networks are generally sparser (less dense), require more comparison steps to connect treatment pairs on average (longer average path length), and show greater variation in the number of connections across treatments (higher irregularity). However, the average number of connections per treatment (mean degree) remains roughly constant as network size increases. 

In comparison with the earlier database of NMAs published between 2000-2019, we observed that newer networks are more likely to contain closed loops and are less often tree-like.
In other words, they are more likely to include direct comparisons between peripheral treatments.
If we are correct in assuming that placebo and standard treatments tend to be the observed `hubs', then this suggests that more recent trials are more likely to include comparisons between competing active treatments.
The other main differences we observed were that on average, networks in the 2023 sample tended to have more treatments, more multi-arm trials, lower density, and longer average path lengths. 
The larger number of treatment nodes likely reflects medical developments over time that lead to an increase in the number of available treatments and the related evidence. 
Despite these changes, the key distributional and scaling properties of all the network metrics were consistent across the two time periods including the characteristic hub--periphery structure.

Previously, Papakonstantinou et al. \supercite{papakonstantinou2020network} analysed 213 NMAs, a restricted subset of the 456 networks compiled by Petropoulou et al.,\supercite{petropoulou2017bibliographic} which covered publications between 1999 and 2015. Their sample was restricted to networks of binary or continuous outcomes, with sufficient data to reproduce the original analyses, and excluded networks showing evidence of inconsistency. Their reported median (IQR width) number of treatments was 6(4) and unipartite density was 0.42 (0.18), matching the median values in our 2000--2019 database. The density distribution was, however, more dispersed in our sample (IQR width 0.29). They also reported a median (IQR width) of 2 (6) for design-by-treatment inconsistency degrees of freedom, close to 2 (6.5) in our historical database and 3 (6) in the 2023 sample. Thus, the comparison provides additional support for the similarities and differences in network characteristics observed across these samples, despite differences in the underlying selection criteria. 

We also compared network characteristics across the five ICD-11 categories containing at least 25 networks. Most of the identified differences were observed in the Neoplasms category. Despite containing relatively few trials, these networks included comparatively many treatments and were  dominated by two-arm trials. This combination produced relatively sparse evidence structures, in which treatments were connected through fewer trials and fewer direct comparisons, corresponding to lower density, lower clustering and longer average path lengths.

We believe that this work provides the most comprehensive analysis of NMA network structure to date. 
Nevertheless, some limitations remain.
For example, NMA networks are relatively small (10-300 nodes) compared with typical networks studied in network science (hundreds of thousands of nodes), so many of the metrics we used, such as clustering, assortativity and path length, may be sensitive to changes in only a small number of nodes or edges. 
Furthermore, because of these size restrictions, we characterised degree distributions across the entire sample of networks.
We therefore expect the degree distributions of individual networks to vary. 
These limitations were more pronounced in the comparison of different clinical topics, where categories were limited to 25--49 networks each.
The fact that the Neoplasms group showed the most significant differences may be due to the fact this was the largest category, and therefore provided the greatest statistical power.

These results suggest that real NMA networks follow additional structural principles that are not captured by the numbers of treatments, trials, and arms alone.
The departures from the null model we observed indicate the presence of additional network generating mechanisms, beyond the random allocation of trial arms.
This motivates two directions for future work: first, to develop more realistic network generating models that reproduce the key structural characteristics of NMA networks; and second, to investigate how these characteristics affect the performance of NMA methods.

\begin{Backmatter}


\paragraph{Funding Statement}

Xinrui Shi was funded by the Engineering and Physical Sciences Research Council (EPSRC) through the Centre for Doctoral Training in Computational Statistics and Data Science (COMPASS), grant code EP/S023569/1. Monika Halicka and Katie Webster were supported by the NIHR Bristol Evidence Synthesis Group (NIHR153861). Adriani Nikolakopoulou received funding from the European Union’s Horizon Europe research and innovation programme under the Marie Skłodowska-Curie Actions ERA Fellowships programme (grant 101244226). Ayalvadi Ganesh was partly supported by UKRI grant EP/Y028732/1.  Annabel L Davies was funded by an EPSRC fellowship, grant code EP/Y007905/1. 

\paragraph{Competing Interests}
The authors declare that no competing interests exist. 

\paragraph{Data Availability Statement}
Data and code to reproduce the analyses in this paper are provide at the following GitHub repository: \url{https://github.com/Xinrui-Shi/NMA-network-structure-analysis}.

\paragraph{Ethical Standards}
The research meets all ethical guidelines, including adherence to the legal requirements of the study country.

\paragraph{Author Contributions}
XS: Data curation; Formal analysis; Investigation; Methodology; Software; Visualisation; Writing - original draft.
MH: Data curation.
CL: Data curation.
KW: Data curation.
AS: Data curation.
AN: Methodology; Resources. 
TP: Methodology; Resources. 
AG: Methodology; Supervision; Writing - review and editing.
ALD: Conceptualisation; Data curation; Methodology; Project administration; Supervision; Validation; Writing - review and editing.

\printbibliography

\end{Backmatter}
\newpage
\appendix 
\renewcommand\thefigure{\thesection.\arabic{figure}}
\renewcommand\thetable{\thesection.\arabic{table}}
\section{Search strategy and data extraction}\label{App:search}
\setcounter{figure}{0} 
\setcounter{table}{0} 

\subsection{Search strategy}
We used a search strategy from a series of previous reviews of NMAs \supercite{nikolakopoulou2014characteristics, petropoulou2017bibliographic, zarin2017characteristics, papakonstantinou2020network, veroniki2021reporting}. We performed the search on 23/05/2024. The number of hits for each search is shown at the end of each line.

\begin{verbatim}
Embase <1974 to 2024 May 22>
Ovid MEDLINE(R) ALL <1946 to May 22, 2024>

1	(network* adj3 (meta-analy* or metanaly* or metaanaly* or met analy*)).mp.	27142
2	(MTC adj3 (meta-analy* or metanaly* or metaanaly* or met analy*)).mp.	129
3	(indirect* adj comparison*).mp.	7775
4	(mixed treatment* adj comparison*).mp.	1556
5	(multiple treatment* adj comparison*).mp.	351
6	(multi-treatment* adj comparison*).mp.	12
7	(simultaneous* adj comparison*).mp.	1215
8	 mixed comparison*.mp.	107
9	(umbrella adj3 (meta-analy* or metanaly* or metaanaly* or met analy*)).mp.	768
10	or/1-9	35336
11	limit 10 to yr="2023"	4908
12	remove duplicates from 11	2972
13	conference abstract.pt.	5163731
14	12 not 13	2385
\end{verbatim}

\subsection{Screening and eligibility criteria}
The search strategy returned 2385 hits. One reviewer (AD) screened all articles (full text) using the online tool Covidence \supercite{Covidence}.

We included papers published in 2023 that presented the results of an original NMA of randomised controlled trials (RCTs) comparing at least 4 interventions (e.g. distinct treatments, different doses/versions of the same treatment, or classes of treatment analysed as a single node). We excluded NMAs of diagnostic test accuracy studies, non-human participant trials, and non-randomised studies. Of the 2385 search results, 1162 papers were eligible for inclusion. Table \ref{tab:exclusion_reasons} summarises reasons for exclusion. Examples of papers that did not describe an original NMA include protocols, commentaries, methodological papers, umbrella reviews, and re-analyses. 

\begin{table}[ht]
\centering
\begin{tabular}{lr}
\hline
Reason for exclusion & Number of papers \\
\hline
Paper did not describe an original NMA      & 657 \\
Studies were not randomised controlled trials            & 304 \\
Network contained fewer than $4$ treatments          & 154 \\
Not enough information to assess eligibility   & 29 \\

NMA of trials on non-human participants              & 25 \\
Paper retracted & 21 \\
Paper not published in 2023              & 3 \\
\hline
\end{tabular}
\caption{Reasons for excluding papers during the screening process.}
\label{tab:exclusion_reasons}
\end{table}

\subsection{Data extraction}

We used a predefined data extraction form developed in REDCap for a set of previous reviews of NMAs \supercite{nikolakopoulou2014characteristics, petropoulou2017bibliographic, zarin2017characteristics, papakonstantinou2020network, veroniki2021reporting}. Of the 1162 eligible networks, 777 networks reported the necessary data to reconstruct the network structure (including sample size per arm). We took a random sample of 300 of these networks for extraction. 
Extraction was performed by a single reviewer (AD, MH, CL, AS, XS, KW) and checked by a second reviewer (AD, MH, XS). 

When papers presented more than one NMA (e.g. corresponding to  different outcomes), we extracted the network corresponding to the primary analysis. If the primary analysis was not clearly specified, we extracted the network corresponding to the first reported network plot. 

For each NMA we extracted the trial-level data required to reconstruct the network structure; the trial name, year of publication, treatment arms, number of participants per arm, and if available, the outcome data. We labelled each network based on the primary target condition (if medical) or topic (e.g. what are the interventions aiming to ‘treat’ or ‘prevent’ or ‘improve’). Medical conditions were then categorised according to the International Classification of Diseases 11th Revision \supercite{ICD-11}. Non-medical conditions were categorised into dentistry, education, and other (non-medical). We also categorised the network according to the type of intervention comparison: (i) pharmacological vs placebo (all treatment nodes are pharmacological treatments plus there is a placebo or control node(s)), (ii) pharmacological vs pharmacological (all treatment nodes are pharmacological treatments and there is no placebo or obvious control group), (iii) non-pharmacological versus any (the network includes at least one non-pharmacological treatment).

\section{Null model simulation}
\subsection{Simulation procedure}
\label{sec:null_simulation}
\setcounter{figure}{0} 
\setcounter{table}{0} 

\begin{enumerate}
    \item Sampled $(M,N,S)$ jointly using a three-dimensional Gaussian copula to model their empirical joint distribution, fitted by maximum pseudo-likelihood using the R package \textit{copula}. The resulting tuples preserve the empirical marginal distributions of $M$, $N$, and $S$ while approximating their observed dependence structure.
    \item For each tuple $(M,N,S)$, generate a fixed-edge bipartite Erd\H{o}s--R\'enyi graph by selecting $S$ distinct trial–treatment connections uniformly at random from the $MN$ possible connections.
    \item Check whether $S<2M$, and if fails return to step 1.
    \item Check whether the graph satisfies the requirements of an NMA network. If any condition is not satisfied, rewire the graph until the condition is met or the maximum number of attempts is reached: 
\begin{enumerate}
\item Check whether \textit{every trial has degree at least two.} If not, \textbf{repair trial degrees:} for each trial with degree less than two, move an eligible edge from a trial with degree greater than two, avoiding duplicate edges. Repeat until all trial degrees are at least two.

\item Check whether  \textit{every treatment has degree at least one}. If not, \textbf{repair treatment degrees:} for each treatment with degree zero, randomly select an edge from all edges incident to treatments with degree greater than one and move it to the target treatment. Repeat until all treatment degrees are at least one.

\item  Check whether \textit{the network is connected.} If not, \textbf{connect components:} select two disconnected components and randomly choose one edge from each. Swap their treatment endpoints, provided that the switch creates no duplicate edges, and repeat until the network is connected or no valid switch can be found.

\end{enumerate}

All rewiring operations preserve the total number of edges.

\end{enumerate}

\paragraph{Summary of simulation failures}

For each sampled tuple $(M,N,S)$, we generate up to 10 independent random edge allocations. For each allocation, if the resulting graph is invalid, we make up to 50 repair attempts, where each attempt sequentially repairs trial degrees, treatment degrees, and disconnected components while preserving the total number of edges, $S$. If all 50 repair attempts fail, a new edge allocation is generated for the same tuple; if all 10 allocations fail, the tuple is rejected.  

To obtain 300 qualified networks, we sampled 378 joint parameter tuples, $(M,N,S)$. Of these, 78 were rejected as infeasible because the sampled values could not satisfy the edge-count constraints, while each of the remaining 300 tuples produced one qualified network.
Before rewiring, the random edge allocations included 223 disconnected networks, 295 networks in which at least one trial had degree below 2, and 45 networks in which at least one treatment had degree below 1. These categories are not mutually exclusive.

\subsection{Basic characteristics of null model networks}
\label{sec:compare_null_model}
\begin{figure}[h]
    \centering
    \includegraphics[width=\linewidth]{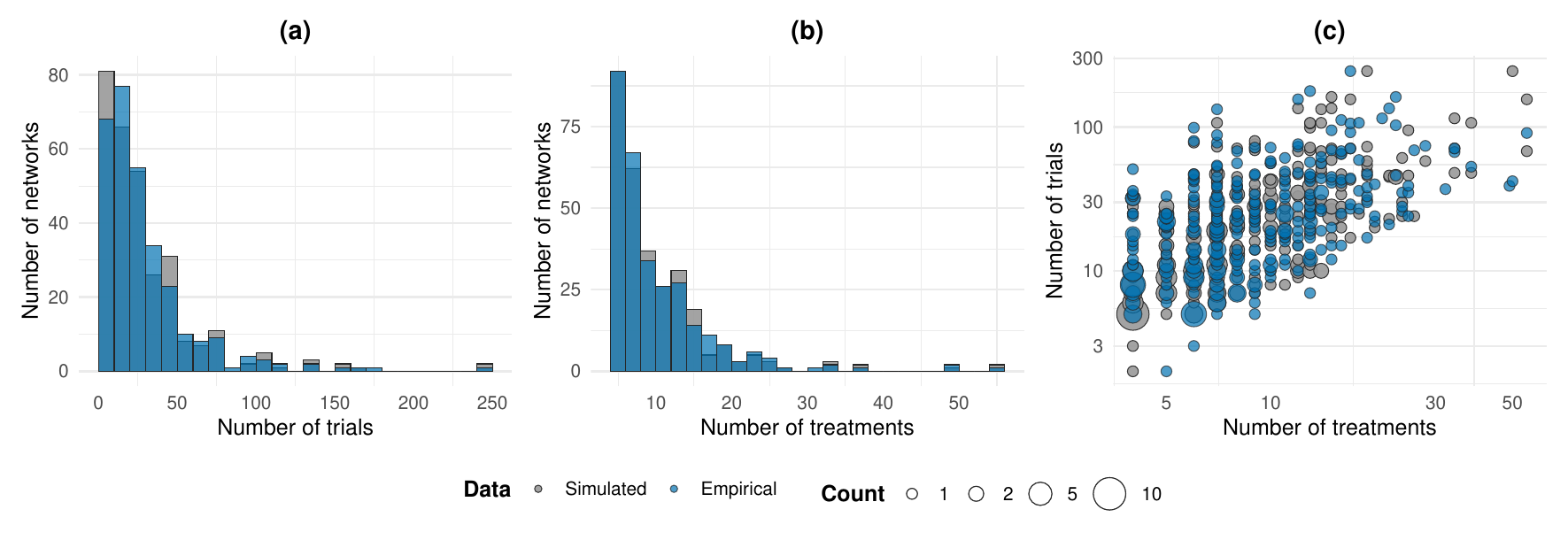}
    \caption{Network-size distributions in the empirical database and sampled networks. Panel (a) shows the distribution of the number of trials per network (bin width 10). Panel (b) shows the distribution of the number of treatments per network using (bin width 2). Panel (c) shows the number of trials against the number of treatments on log--log scales. In panels (b) and (c) each point represents a distinct combination of these two values, and its size indicates the number of networks with that combination.}
    \label{fig:compare_num_emp_sim}
\end{figure}

\begin{figure}[h]
    \centering
    \includegraphics[width=\linewidth]{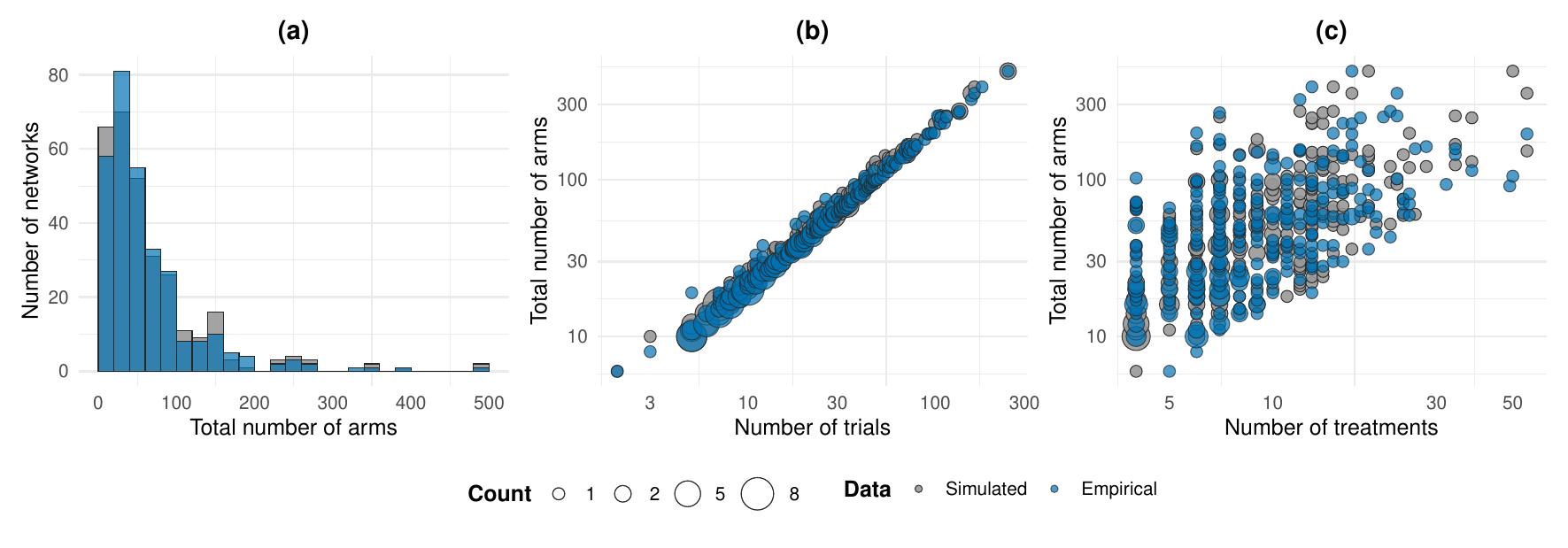}
    \caption{Panel (a) shows the distribution of the total number of arms (bipartite edges) across the empirical and sampled networks (bin width 20). Panels (b) and (c) show the total number of arms in the network against the number of treatments and the number of trials, respectively. Panel (c) is on a log--log scale. In panels (b) and (c), each point represents a distinct combination of the values on each axis, and its size indicates the number of networks with that combination.}
    \label{fig:bi_deg_edge}
\end{figure}

Overall, null model generates networks  which can mimic patterns of basic characteristics observed in empirical networks, shown in Figure~\ref{fig:compare_num_emp_sim} and \ref{fig:bi_deg_edge}.

\section{Power-law  estimation}
\label{sec:fit_power_law}
\setcounter{figure}{0} 
\setcounter{table}{0} 

Let $x_1,\ldots,x_n$ denote the observed node degrees. For a given lower threshold $k_{\min}$, we assume that the degree distribution follows a power law only for $k\geq k_{\min}$. To model the
 power-law tail, we assume integer degree $k$ has probability mass function
\[
p(k\mid\alpha,k_{\min})
=
\frac{k^{-\alpha}}
{\zeta(\alpha,k_{\min})},
\qquad
k\geq k_{\min},
\quad
\alpha>1,
\]

where

\[
\zeta(\alpha,k_{\min})
=
\sum_{j=k_{\min}}^{\infty}j^{-\alpha}
\]

is the Hurwitz zeta function.

\begin{figure}[h!]
    \centering
    \includegraphics[width=\linewidth]{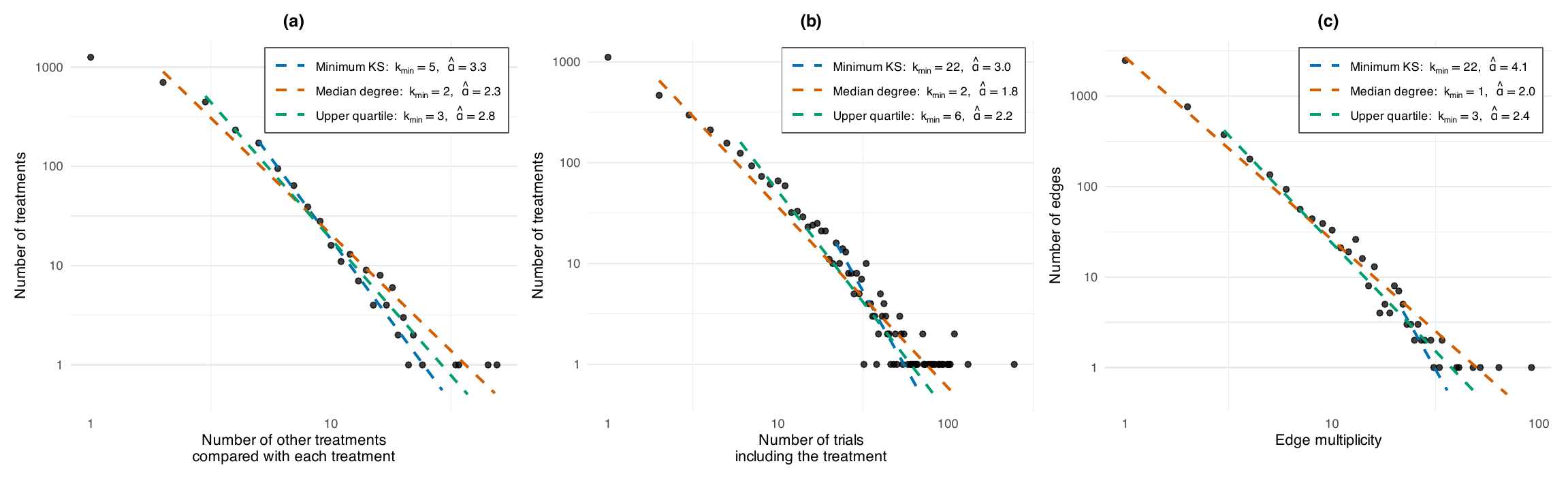}
    \caption{Comparison of fitted power-law distributions with different choices of $k_\text{min}$ under an exact discrete power-law assumption for the empirical sample. Panels (a)-(c) show fitted power laws for the unipartite treatment degree, bipartite treatment degree, and edge multiplicity respectively. }
    \label{fig:power_fit}
\end{figure}

As there are various methods to choose $k_\text{min}$, we selected three methods as follows:
\begin{itemize}
    \item choosing $k_{\min}$ which has minimised Kolmogorov--Smirnov statistic between the empirical and fitted tail distributions.
    \item choosing $k_{\min}$  as the median of the observed degrees.
    \item  choosing $k_{\min}$  as the upper quartile (75\% quartile) of the observed degrees.
\end{itemize}
The selected $k_\text{min}$ and corresponding estimated slope parameters are shown in Figure~\ref{fig:power_fit}.

\setcounter{figure}{0} 
\setcounter{table}{0}

\section{Relationship between network size and weighted unipartite degree}
\label{sec:deg_irr_network_size}
\setcounter{figure}{0} 
\setcounter{table}{0} 

\begin{figure}[H]
    \centering
    \includegraphics[width=0.8\linewidth]{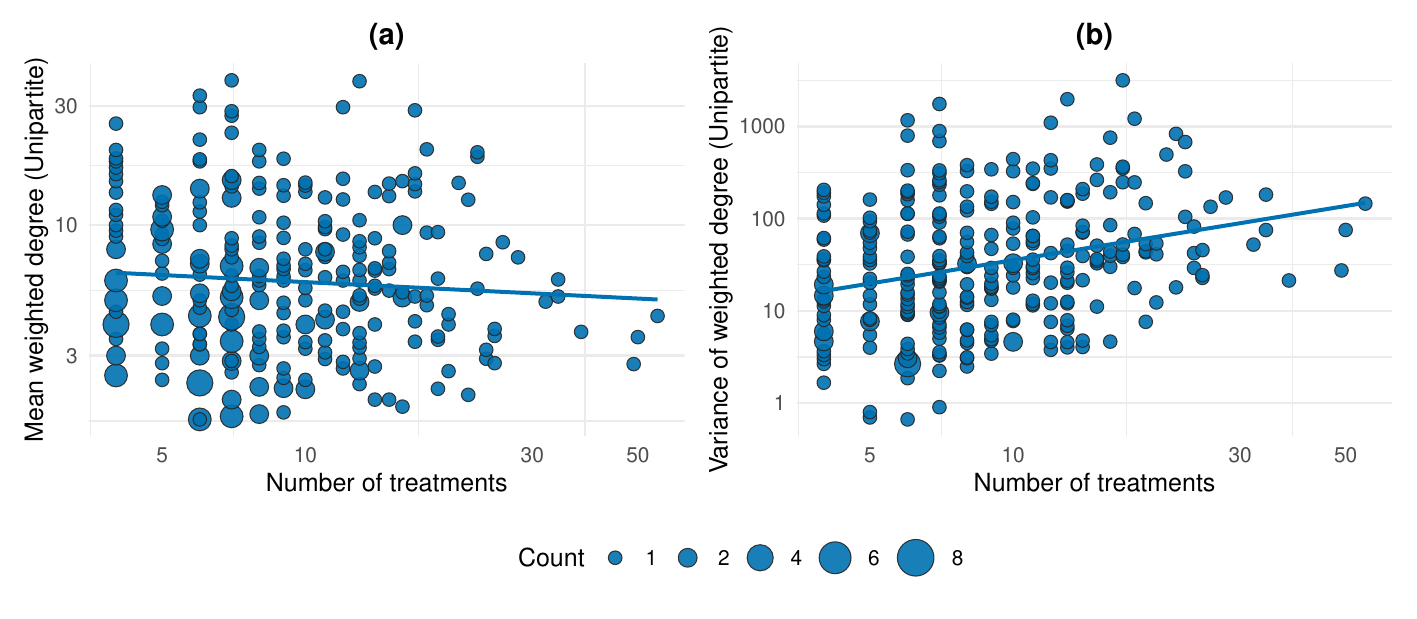}
    \caption{Relationship between network size and weighted unipartite degree in the empirical networks. (a) Mean and (b) variance of weighted unipartite degree as functions of the number of treatments. Point size indicates the number of overlapping networks, and solid lines show fitted linear relationships on log–log scales.}
    \label{fig:explain_irr_N}
\end{figure}

\section{Plots for bipartite trial degree irregularity}
\label{sec:deg_irr_bi}
\setcounter{figure}{0} 
\setcounter{table}{0} 
\begin{figure}[h]
    \centering
    \includegraphics[width=0.9\linewidth]{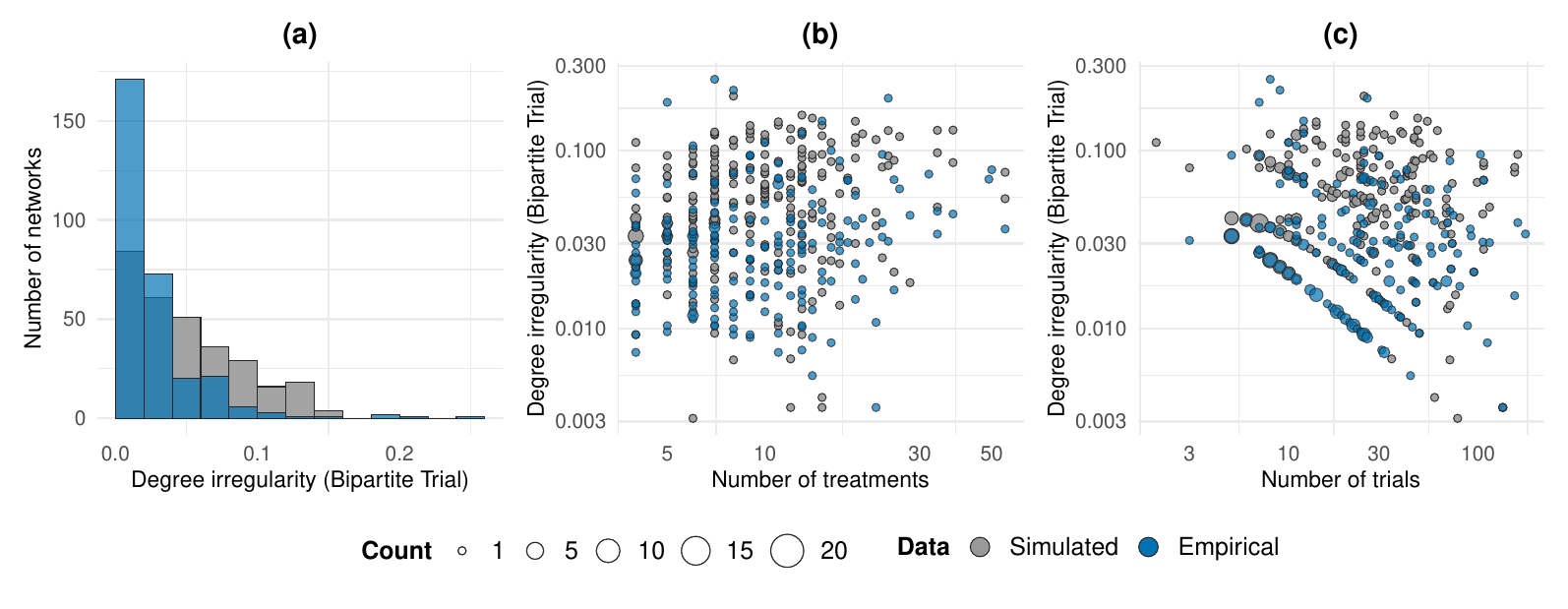}
    \caption{Comparison of bipartite trial degree irregularity between empirical and sampled networks. Panel
(a) shows the frequency distributions using a bin width of 0.02. Panel (b) and (c) show degree irregularity
against the number of treatments and trials, respectively, on log-log scale.}
    \label{fig:bi_irr_trial}
\end{figure}

\begin{figure}[h]
    \centering
    \includegraphics[width=0.9\linewidth]{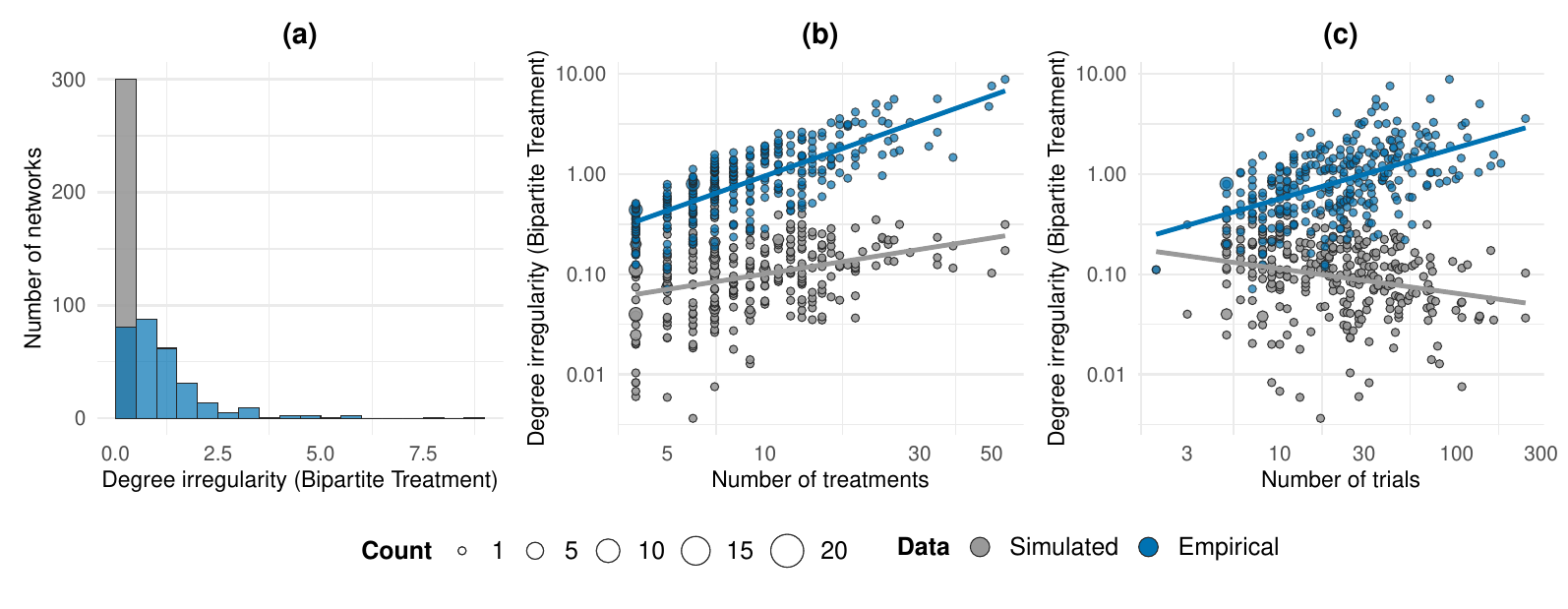}
    \caption{Comparison of bipartite treatment degree irregularity between empirical and simulated networks. Panel
(a) shows the frequency distributions using a bin width of 1. Panel (b) and (c) show degree irregularity
against the number of treatments and trials, respectively, on a log-log scale, with each point representing one network. }
    \label{fig:bi_irr_treat}
\end{figure}

\section{Plots for bipartite average path length}

\setcounter{figure}{0} 
\setcounter{table}{0} 
\label{sec:complements_apl}
\begin{figure}[H]
    \centering
    \includegraphics[width=0.95\linewidth]{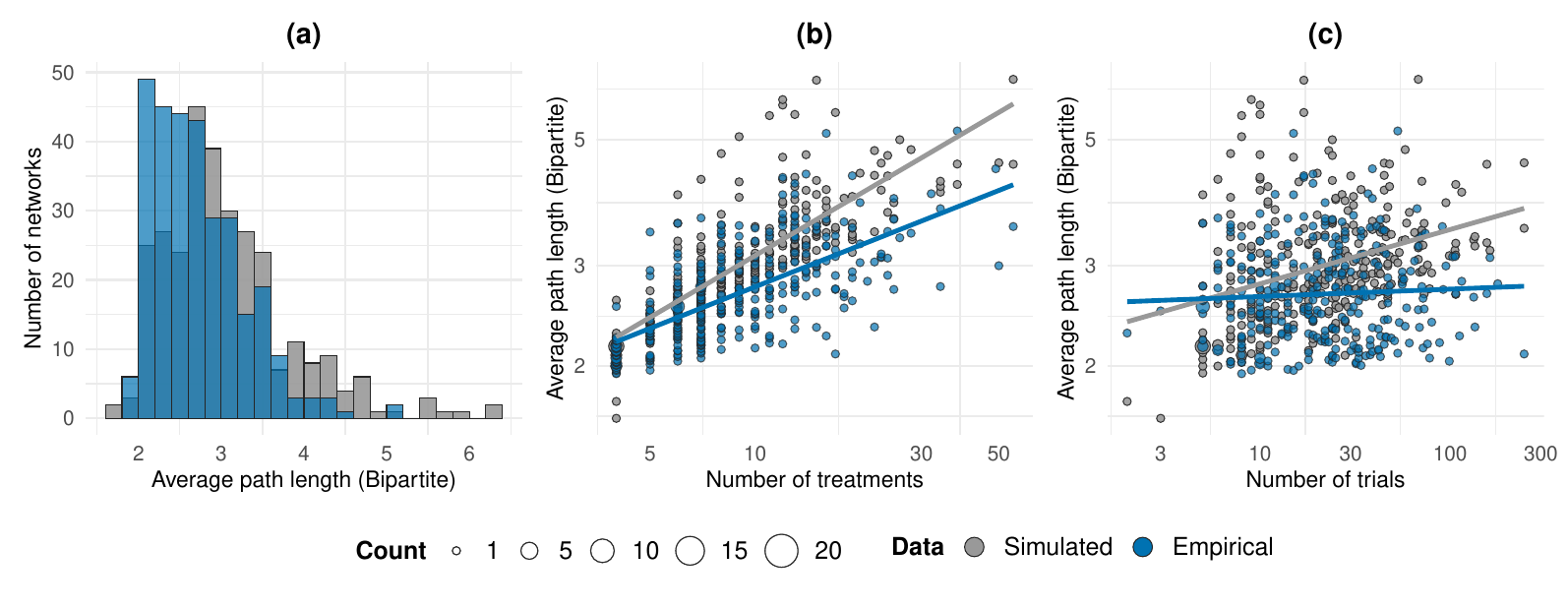}
    \caption{Comparison of bipartite avarage path length between empirical and sampled networks. Panel
(a) shows the frequency distributions using a bin width of 0.2. Panel (b) and (c) show bipartite avarage path length 
against the number of treatments and trials, respectively, on a log-log scale.}
    \label{fig:bi_apl}
\end{figure}

\section{Supplementary results for comparisons across clinical topics}
\setcounter{figure}{0} 
\setcounter{table}{0}

\subsection{Selected subgroup description}
\label{sec:subgroup_descrip}
The studies classified under ``Neoplasms" focused primarily on cancer treatment,
cancer-related supportive care, and oncology safety outcomes. These NMAs
evaluated systemic therapies, immunotherapies, targeted therapies,
chemotherapy combinations, surgical strategies, and supportive interventions
across malignancies including breast cancer, lung cancer, renal cell
carcinoma, urothelial carcinoma, hepatocellular carcinoma, prostate cancer,
colorectal and rectal cancer, melanoma, lymphoma, gastrointestinal stromal
tumours, pancreatic cancer, and head and neck squamous cell carcinoma.

The studies classified under ``Mental, behavioural or neurodevelopmental
disorders" addressed mental health, psychiatric,
neurocognitive, and behavioural conditions. These included depression,
anxiety, bipolar depression, schizophrenia, post-traumatic stress disorder,
obsessive-compulsive disorder, attention-deficit/hyperactivity disorder,
dementia, mild cognitive impairment, frontotemporal dementia, gambling
disorder, internet addiction, postoperative delirium, and specific phobia.
The interventions included pharmacological treatments, psychotherapy, digital
psychotherapy, non-invasive brain stimulation, acupuncture, exercise,
mind--body interventions, and other non-pharmacological approaches.

The studies classified under ``Diseases of the circulatory
system" mainly investigated cardiovascular,
vascular, and cardiometabolic conditions. Topics included coronary artery
disease, chronic coronary syndromes, acute coronary syndromes, ischaemic heart
disease, hypertension, arterial stiffness, heart failure, hypertrophic
cardiomyopathy, paediatric pulmonary arterial hypertension, carotid artery
stenosis, infrapopliteal artery disease, varicose veins, obesity,
diabetes-related foot ulcers, and cardiometabolic health markers.

The studies classified under ``Diseases of the digestive system" focused on gastroenterology, hepatology,
gastrointestinal surgery, and related digestive or oral conditions. These NMAs
examined non-alcoholic fatty liver disease, liver steatosis, chronic hepatitis
B, Crohn's disease, ulcerative colitis, inflammatory bowel disease, reflux
disease, erosive oesophagitis, gastroparesis, Helicobacter pylori treatment,
gastro-oesophageal variceal bleeding prophylaxis, gallstones with common bile
duct stones, colorectal surgery, rectal cancer surgery, anal fistula surgery,
peri-implantitis, periodontal disease, oral submucous fibrosis, and recurrent
aphthous stomatitis.

The studies classified under ``Symptoms, signs or clinical findings, not elsewhere classified" were best characterised as studies of
symptoms, symptom control, and functional outcomes rather than a single
organ-system disease category. A substantial proportion investigated pain and
analgesia, including non-opioid analgesia after adult cardiac surgery,
motor-sparing nerve blocks after total knee arthroplasty, analgesic methods
after arthroscopic rotator cuff repair, regional analgesia for lumbar spine
surgery, perioperative analgesia in children, non-pharmacological pain relief
after cardiac surgery, endodontic sealer effects on postoperative pain, sham
acupuncture for chronic musculoskeletal pain, and analgesic medicines for
acute non-specific low back pain. Other NMAs addressed tinnitus, central
post-stroke pain, post-stroke dysphagia, post-stroke cognitive impairment,
postoperative nausea and vomiting, sleep disturbance, urinary incontinence,
postpartum urinary retention, vasovagal syncope, frailty, childhood diarrhoea,
anxiety, suicide re-attempt prevention, chronic prostatitis/chronic pelvic
pain syndrome, and airway management in out-of-hospital cardiac arrest.

\subsection{Table of adjusted p-values for statistical testing}

\begin{table}[H]
\centering
\small

\resizebox{\textwidth}{!}{%
\begin{tabular}{ll|c|ccccc}
\hline

\multirow{2}{*}{\textbf{Metric}} &
\multirow{2}{*}{ } &
\multirow{2}{*}{\makecell{\textbf{Kruskal--}\\\textbf{Wallis}}} &
\multicolumn{5}{c}{\textbf{Wilcoxon rank-sum}} \\
\cline{4-8}

& & &
\textbf{Neoplasms} &
\textbf{Mental Health} &
\textbf{Circulation} &
\textbf{Digestion} &
\textbf{Symptoms} \\
\hline

\multirow{2}{*}{\makecell[l]{\textbf{Network}\\\textbf{size}}}
& Treatments & 0.22 & 0.78 & 0.77 & 0.30 & 0.77 & 0.88 \\
& Trials     & \textbf{0.01} & \textbf{0.08} & 0.21 & 0.63 & 0.77 & 0.77 \\
\hline

\multirow{2}{*}{\makecell[l]{\textbf{Number of}\\\textbf{edges}}}
& Unipartite
& 0.190 & 0.714 & 0.691 & 0.268 & 0.581 & 0.881 \\
& Bipartite 
& \textbf{0.007} & \textbf{0.067} & 0.202 & 0.572 & 0.714 & 0.714 \\
\hline

\multirow{2}{*}{\textbf{Density}}
& Unipartite & 0.13 & \textbf{0.07} & 0.94 & 0.63 & 0.96 & 0.88 \\
& Bipartite  & 0.22 & 0.69 & 0.77 & 0.41 & 0.77 & 0.88 \\
\hline

\multirow{3}{*}{\makecell[l]{\textbf{Mean}\\\textbf{degree}}}
& Unipartite & \textbf{0.03} & \textbf{0.01} & 0.73 & 0.63 & 0.63 & 0.94 \\
& Bi-trial & 0.11 & \textbf{0.07} & 0.77 & 0.63 & 0.94 & 0.97 \\
& Bi-treatments & \textbf{0.00} & \textbf{0.00} & 0.30 & 0.95 & 0.83 & 0.83 \\
\hline

\multirow{3}{*}{\makecell[l]{\textbf{Degree}\\\textbf{irregularity}}}
& Unipartite & 0.14 & 0.83 & 0.71 & 0.21 & 0.94 & 0.77 \\
& Bi-trial & 0.11 & \textbf{0.07} & 0.71 & 0.63 & 0.88 & 0.98 \\
& Bi-treatments & 0.13 & 0.88 & 0.73 & 0.19 & 0.94 & 0.73 \\
\hline

\multirow{2}{*}{\makecell[l]{\textbf{Degree}\\\textbf{assortativity}}}
& Unipartite & 0.67 & 0.54 & 0.94 & 0.83 & 0.77 & 0.94 \\
& Bipartite  & 0.62 & 0.88 & 0.88 & 0.94 & 0.73 & 0.77 \\
\hline

\makecell[l]{\textbf{Clustering}\\\textbf{coefficient}}
& Unipartite & \textbf{0.04} & \textbf{0.01} & 0.79 & 0.77 & 0.88 & 0.94 \\
\hline

\makecell[l]{\textbf{Average}\\\textbf{path length}}
& Unipartite & 0.11 & \textbf{0.03} & 0.88 & 0.84 & 0.83 & 0.95 \\
\hline

\end{tabular}%
}

\caption{Benjamini--Hochberg adjusted $p$-values for field-level comparisons
of empirical network metrics. The Kruskal--Wallis column tests whether each
metric differs across the five selected ICD categories. The Wilcoxon rank-sum
columns compare each category with the overall empirical distribution.
Bold values indicate p value fewer than $0.1$.}
\label{tab:field_pval}

\end{table}

\subsection{Table of metrics in five selected fields}
\begin{table}[htbp]
\centering
\small

\resizebox{\textwidth}{!}{%
\begin{tabular}{ll|cccccc}
\hline

\textbf{Metric} &
\textbf{ } &
\textbf{Overall} &
\textbf{Neoplasms} &
\textbf{Mental Health} &
\textbf{Circulation} &
\textbf{Digestion} &
\textbf{Symptoms} \\
\hline

\multirow{2}{*}{\makecell[l]{\textbf{Network}\\\textbf{size}}}
& Treatments & $8.00\,(7.00)$ & $9.00\,(8.00)$ & $9.00\,(6.00)$ & $7.00\,(4.00)$ & $7.00\,(7.75)$ & $9.00\,(7.00)$ \\
& Trials     & $\mathbf{22.00\,(27.00)}$ & $\mathbf{14.00\,(15.00)}$ & $26.00\,(18.00)$ & $18.00\,(16.00)$ & $22.00\,(17.25)$ & $30.00\,(29.00)$ \\
\hline

\multirow{2}{*}{\makecell[l]{\textbf{Number of}\\\textbf{edges}}}
& Unipartite & $10.00\,(12.00)$ & $9.00\,(12.00)$ & $13.00\,(13.00)$ & $7.00\,(7.00)$ & $7.00\,(11.00)$ & $12.00\,(8.50)$ \\
& Bipartite & $\mathbf{45.00\,(56.00)}$ & $\mathbf{28.00\,(33.00)}$ & $58.00\,(38.00)$ & $36.00\,(35.00)$ & $44.50\,(33.50)$ & $62.00\,(58.50)$ \\
\hline

\multirow{3}{*}{\makecell[l]{\textbf{Degree}\\\textbf{irregularity}}}
& Unipartite & $0.80\,(0.92)$ & $0.86\,(0.74)$ & $0.82\,(0.87)$ & $0.43\,(0.61)$ & $0.91\,(0.73)$ & $1.07\,(1.15)$ \\
& Bi-trial & $0.02\,(0.03)$ & $\mathbf{0.00\,(0.02)}$ & $0.01\,(0.03)$ & $0.00\,(0.02)$ & $0.01\,(0.03)$ & $0.01\,(0.02)$ \\
& Bi-treatments & $0.86\,(0.96)$ & $0.86\,(0.89)$ & $0.86\,(0.93)$ & $0.44\,(0.65)$ & $0.91\,(0.69)$ & $1.17\,(1.31)$ \\
\hline

\multirow{2}{*}{\makecell[l]{\textbf{Degree}\\\textbf{assortativity}}}
& Unipartite & $-0.64\,(0.32)$ & $-0.71\,(0.30)$ & $-0.61\,(0.28)$ & $-0.68\,(0.46)$ & $-0.71\,(0.37)$ & $-0.67\,(0.14)$ \\
& Bipartite  & $-0.11\,(0.14)$ & $-0.13\,(0.14)$ & $-0.11\,(0.10)$ & $-0.08\,(0.25)$ & $-0.08\,(0.08)$ & $-0.13\,(0.08)$ \\
\hline

\multirow{2}{*}{\textbf{Density}}
& Unipartite & $0.33\,(0.27)$ & $\mathbf{0.29\,(0.13)}$ & $0.33\,(0.24)$ & $0.36\,(0.24)$ & $0.29\,(0.22)$ & $0.29\,(0.34)$ \\
& Bipartite  & $0.26\,(0.17)$ & $0.23\,(0.18)$ & $0.25\,(0.16)$ & $0.33\,(0.17)$ & $0.29\,(0.21)$ & $0.24\,(0.19)$ \\
\hline

\multirow{3}{*}{\makecell[l]{\textbf{Mean}\\\textbf{degree}}}
& Unipartite & $\mathbf{2.42\,(1.00)}$ & $\mathbf{2.00\,(0.79)}$ & $2.50\,(1.25)$ & $2.00\,(1.29)$ & $2.20\,(0.61)$ & $2.47\,(0.61)$ \\
& Bi-trial & $2.07\,(0.18)$ & $\mathbf{2.00\,(0.12)}$ & $2.07\,(0.17)$ & $2.00\,(0.10)$ & $2.06\,(0.21)$ & $2.06\,(0.13)$ \\
& Bi-treatments & $\mathbf{4.78\,(5.52)}$ & $\mathbf{2.86\,(2.25)}$ & $6.33\,(5.54)$ & $5.25\,(4.08)$ & $3.89\,(3.84)$ & $5.20\,(4.64)$ \\
\hline

\makecell[l]{\textbf{Clustering}\\\textbf{coefficient}}
& Unipartite & $\mathbf{0.28\,(0.45)}$ & $\mathbf{0.09\,(0.29)}$ & $0.38\,(0.34)$ & $0.11\,(0.55)$ & $0.26\,(0.35)$ & $0.22\,(0.42)$ \\
\hline

\makecell[l]{\textbf{Average}\\\textbf{path length}}
& Unipartite & $1.74\,(0.42)$ & $\mathbf{1.90\,(0.47)}$ & $1.75\,(0.46)$ & $1.71\,(0.44)$ & $1.71\,(0.38)$ & $1.78\,(0.56)$ \\
\hline

\end{tabular}%
}

\caption{Comparison of network metrics across selected ICD categories in the 2023 empirical sample. Values are reported as median (interquartile range (IQR)).}
\label{tab:field_metrics_median_iqr}

\end{table}

\newpage

\subsection{Comparison figures for distributions of network metrics}

Across the following figures, each network metric is divided into 15 equal-width bins. Grey bars show the distribution across all 300 empirical networks as a reference, while coloured lines show the corresponding distributions within the five selected clinical topics: Neoplasms (red), Mental Health (olive), Circulation (green), Digestion (blue), and Symptoms (magenta). The y-axis gives the proportion of networks falling within each bin, calculated across all networks for the grey bars and separately within each clinical topic for the coloured lines. The x-axis gives the corresponding network metric value.

\begin{figure}[!htbp]
    \centering
    \includegraphics[width=0.9\linewidth]{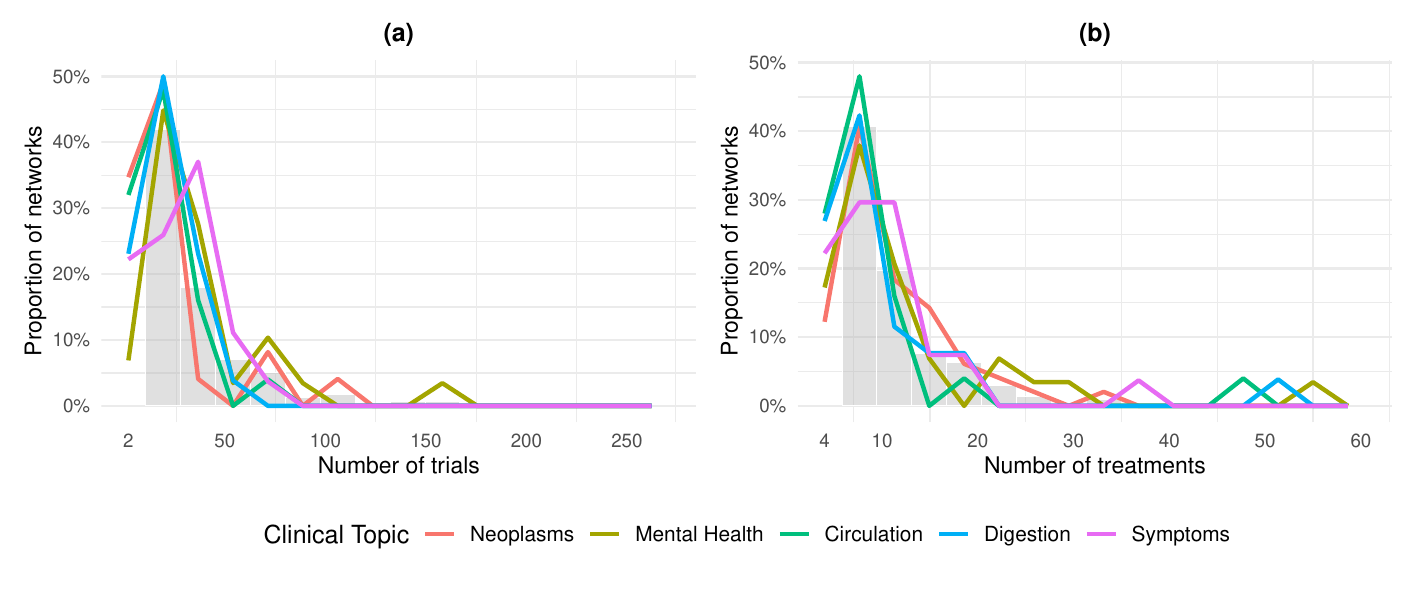}
    \caption{Distributions of network size in selected clinical topics for (a) number of trials and (b) number of treatments.}
    \label{fig:field_network_size}
\end{figure}

\begin{figure}[!htbp]
    \centering
    \includegraphics[width=\linewidth]{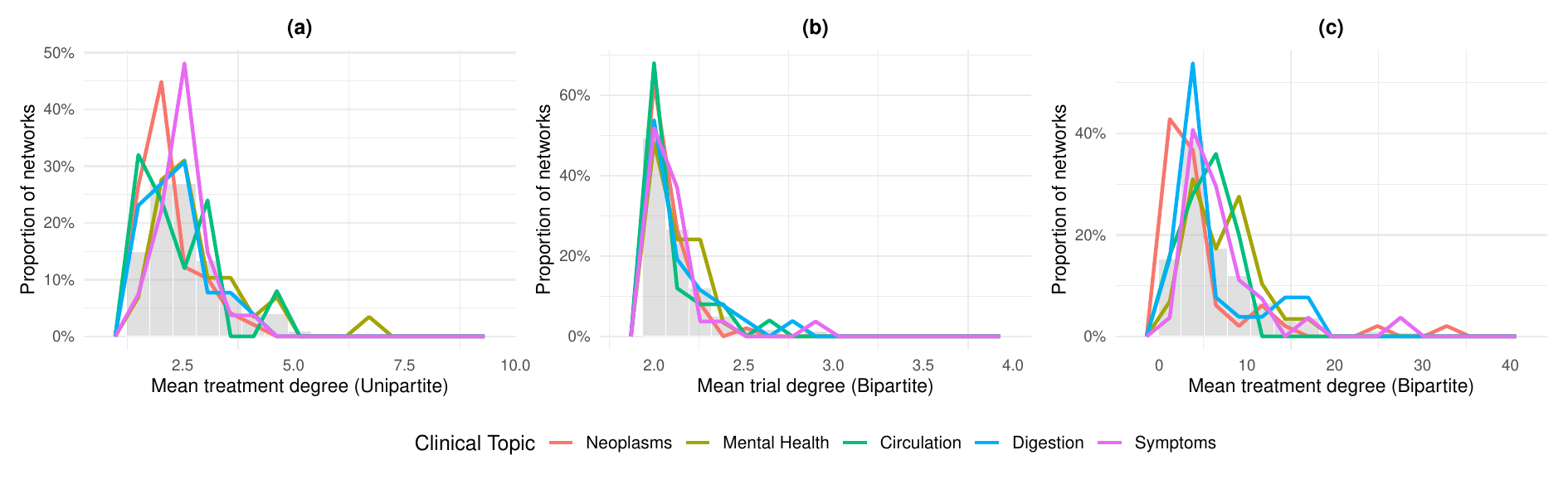}
    \caption{Distributions of mean degree in selected clinical topics for (a) unipartite networks, (b) trial nodes in bipartite networks, and (c) treatment nodes in bipartite networks.}
    \label{fig:field_mean_degree}
\end{figure}

\begin{figure}[!htbp]
    \centering
    \includegraphics[width=0.8\linewidth]{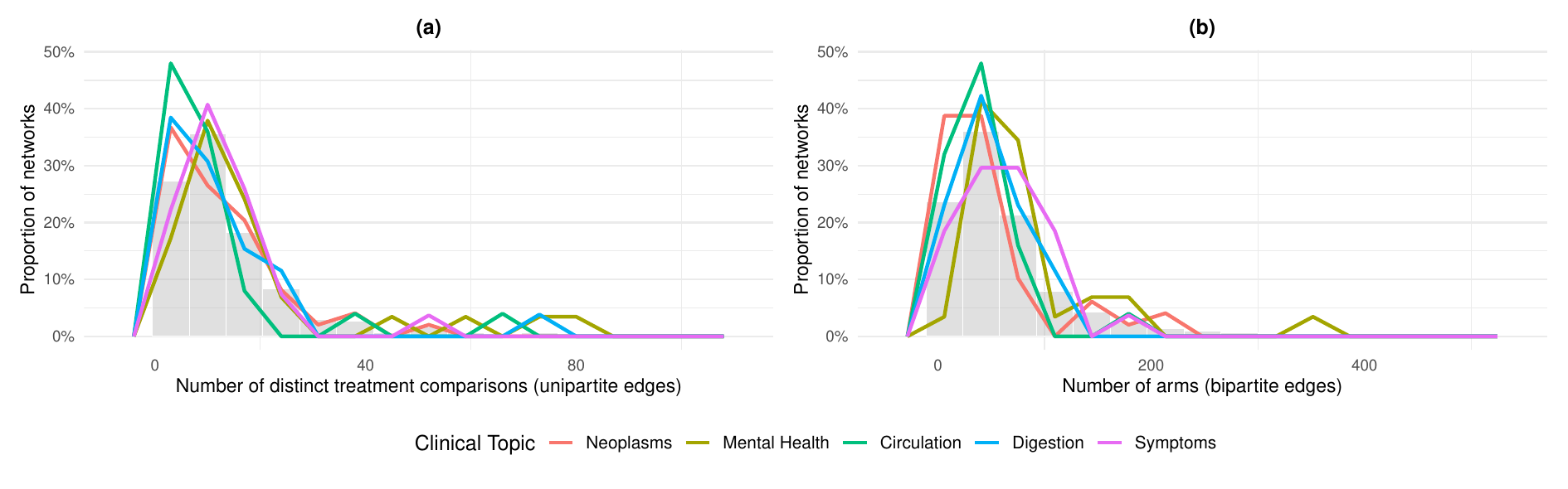}
    \caption{Distributions of number of edges in selected clinical topics for (a) unipartite networks, (b)  bipartite networks.}
    \label{fig:field_total_edge}
\end{figure}

\begin{figure}[!htbp]
    \centering
    \includegraphics[width=0.8\linewidth]{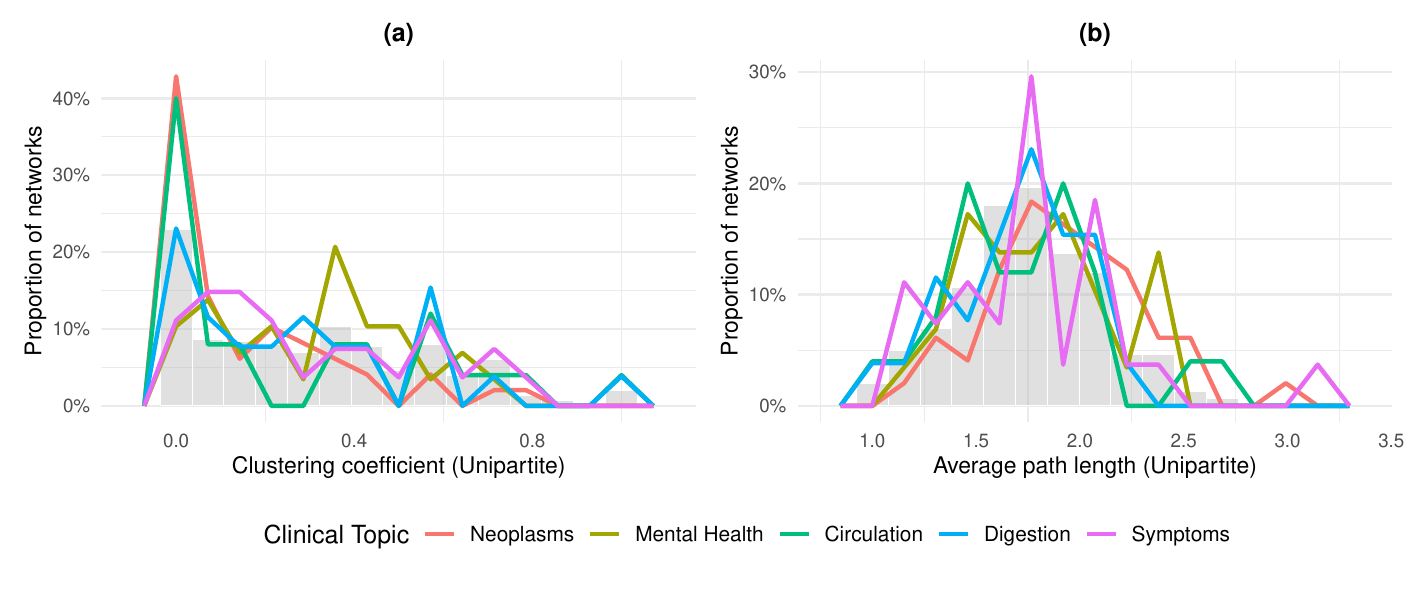}
    \caption{Distributions of unipartite (a) clustering coefficient and (b) average path length in selected clinical topics.}
    \label{fig:field_clustering_apl}
\end{figure}

\begin{figure}[!htbp]
    \centering
    \includegraphics[width=0.8\linewidth]{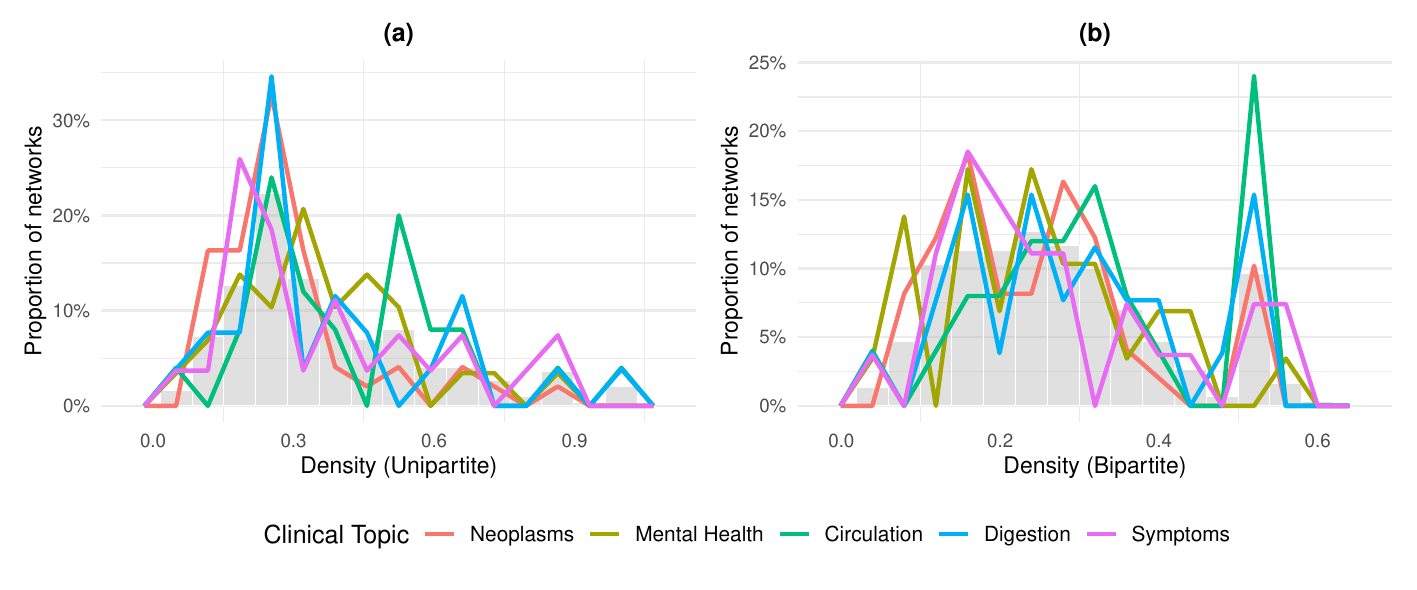}
    \caption{Distributions of density in selected clinical topics for (a) unipartite networks and (b) bipartite networks.}
\end{figure}

\begin{figure}[!htbp]
    \centering
    \includegraphics[width=0.8\linewidth]{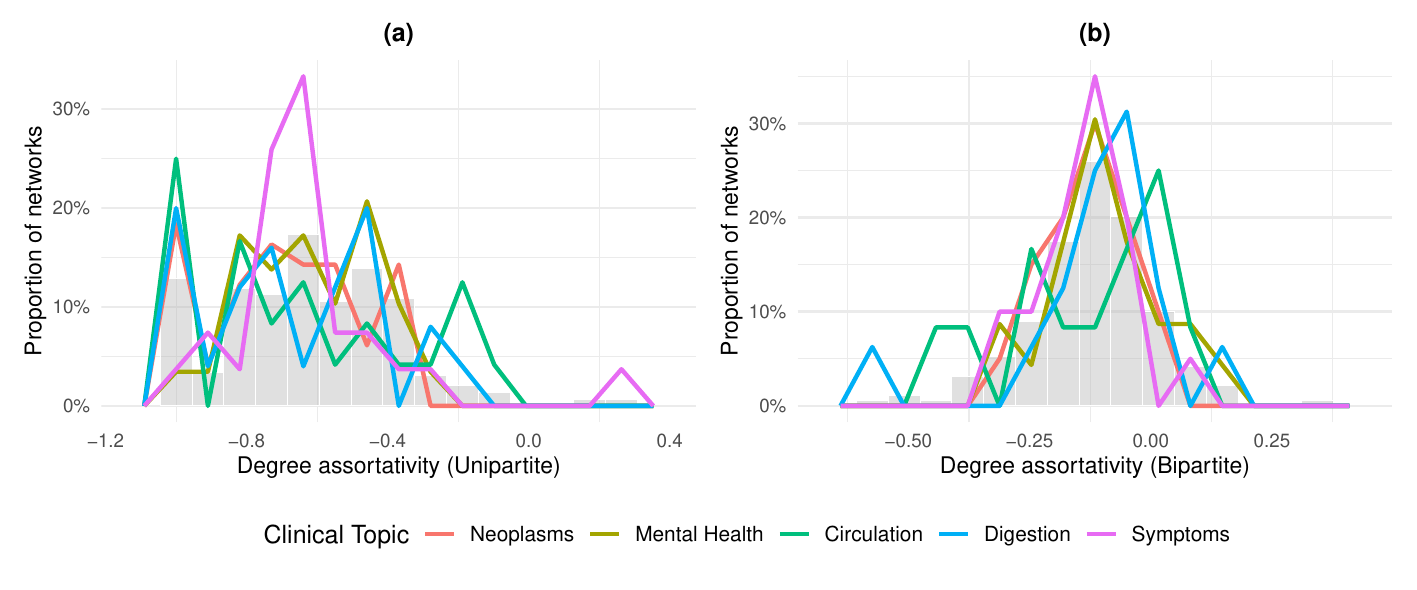}
    \caption{Distributions of degree assortativity in selected clinical topics for (a) unipartite networks and (b) bipartite networks.}
\end{figure}

\begin{figure}[!htbp]
    \centering
    \includegraphics[width=\linewidth]{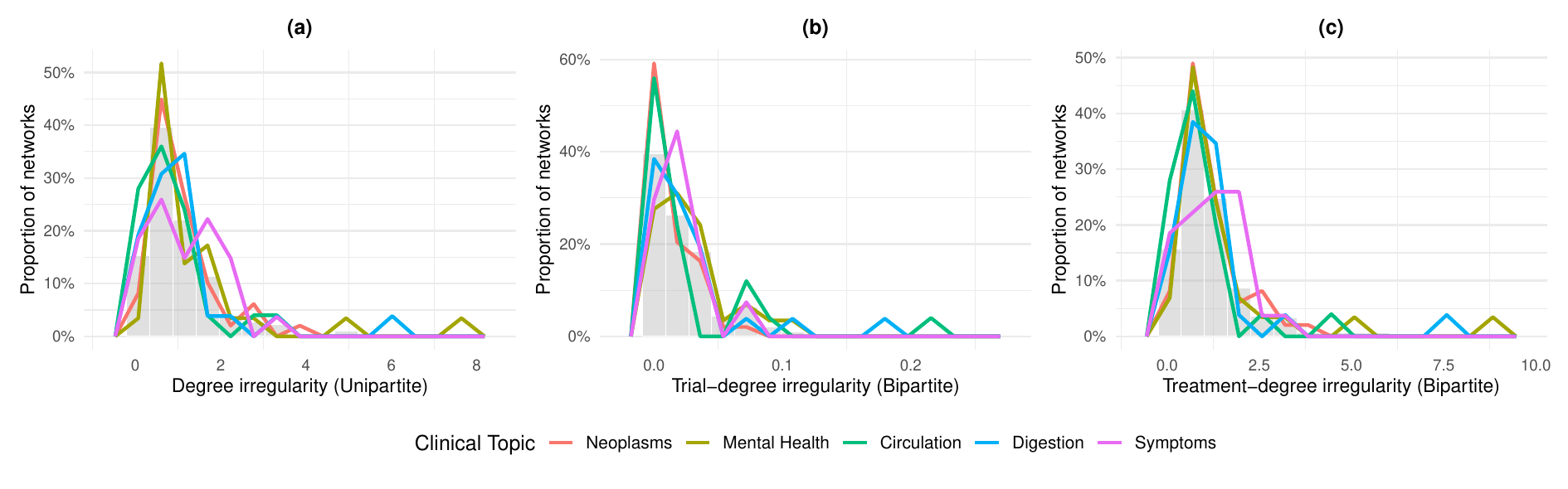}
    \caption{Distributions of degree irregularity in selected clinical topics for (a) unipartite networks, (b) trial nodes in bipartite networks, and (c) treatment nodes in bipartite networks.}
\end{figure}

\section{Comparison with the previous database 2000-2019}
\label{sec:old_compares}
\setcounter{figure}{0} 
\setcounter{table}{0} 

\begin{figure}[H]
    \centering
    \includegraphics[width=\linewidth]{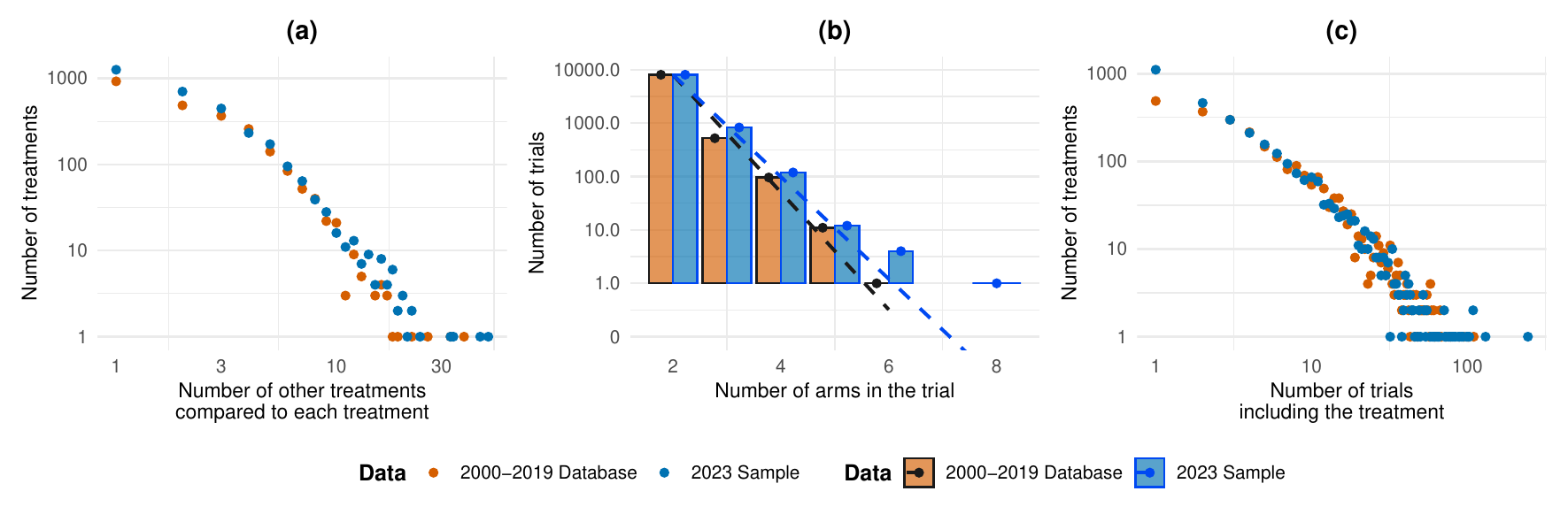}
    \caption{Degree distributions for the networks in the previous database (2000-2019) compared with those in the 2023 sample. Panel (a) shows the distribution of treatment degrees in the unipartite representation (the number of other treatments compared to each treatment). Panel (b) shows the distribution of trial degrees in the bipartite representation (the number of arms in each trial). Panel (c) shows the distribution of treatment degrees in the bipartite representation (the number of trials per treatment). The y-axes in all panels are on the log scale, the x-axis are on the log scale in  (a) and (c).}
    \label{fig:deg_compare_old}
\end{figure}

\begin{figure}[H]
    \centering
    \includegraphics[width=0.75\linewidth]{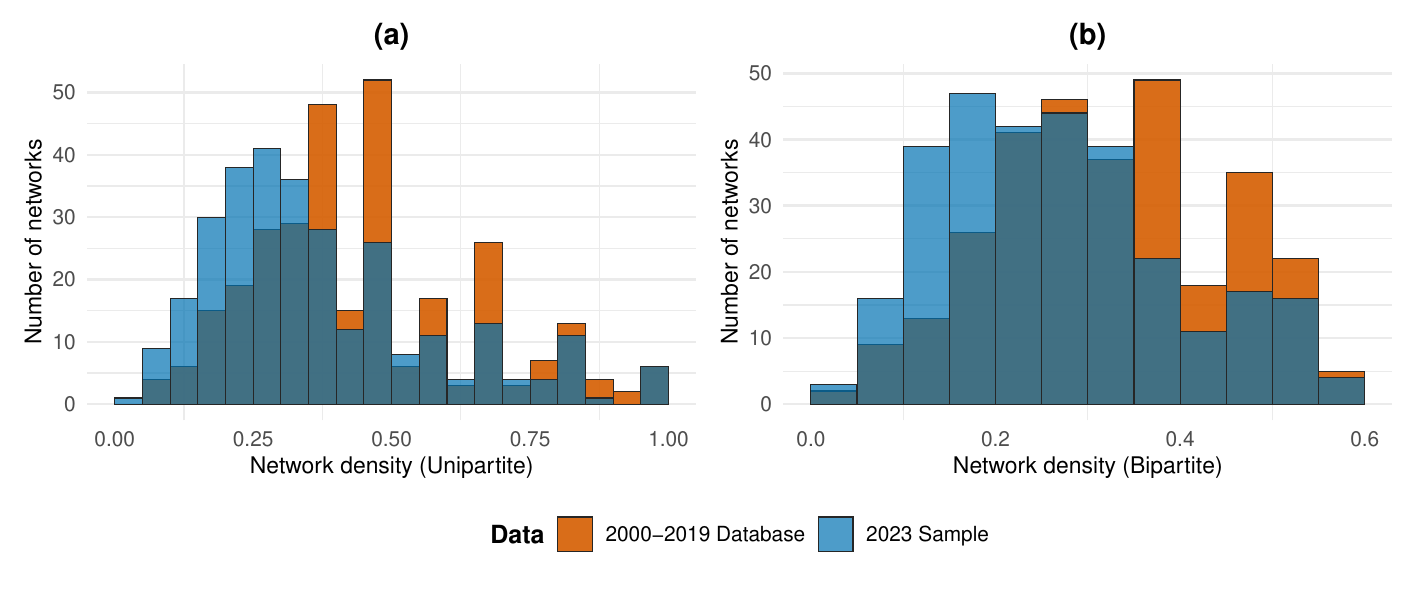}
    \caption{Distributions of network density in the previous database 2000-2019 (orange) and the 2023 sample (blue) for (a) unipartite networks and (b) bipartite networks. Both histograms use a bin width of 0.05.}
    \label{fig:placeholder}
\end{figure}

\begin{figure}[H]
    \centering
    \includegraphics[width=0.75\linewidth]{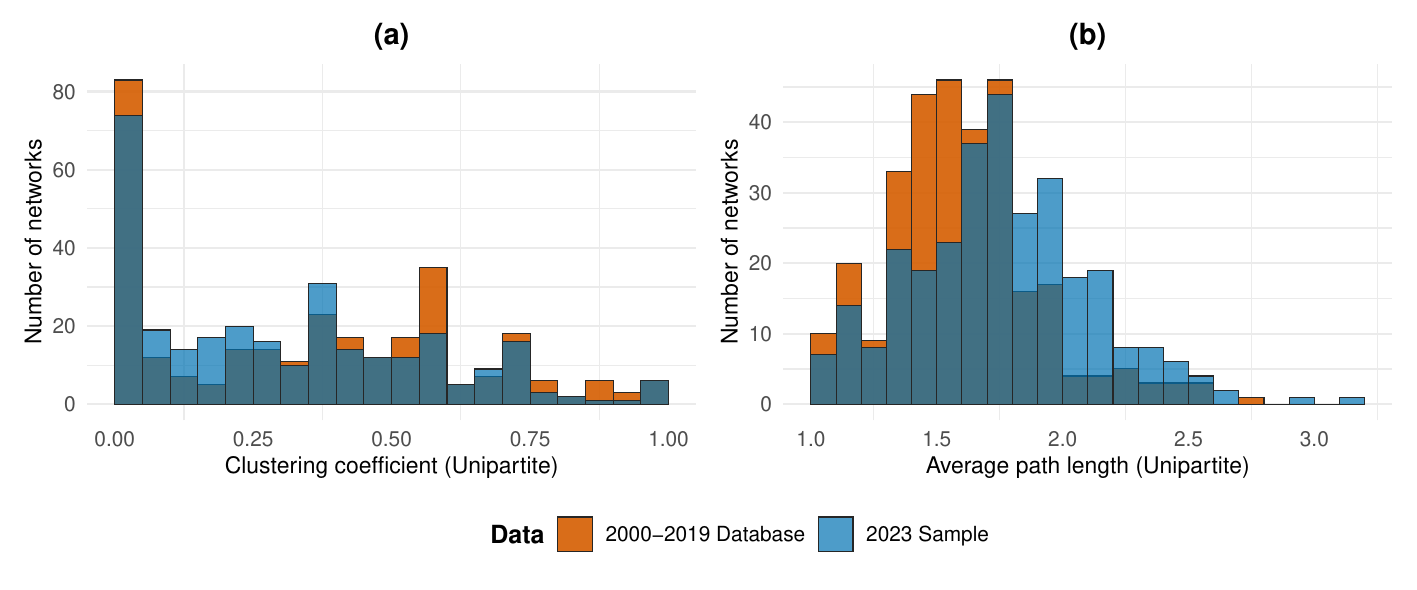}
    \caption{ Distributions of (a) the unipartite clustering coefficient, using a bin width of 0.05, and (b) unipartite average path length, using a bin width of 0.1, in the previous database 2000-2019 (orange) and the 2023 sample (blue).}
    \label{fig:placeholder}
\end{figure}

\begin{figure}[H]
    \centering
    \includegraphics[width=0.75\linewidth]{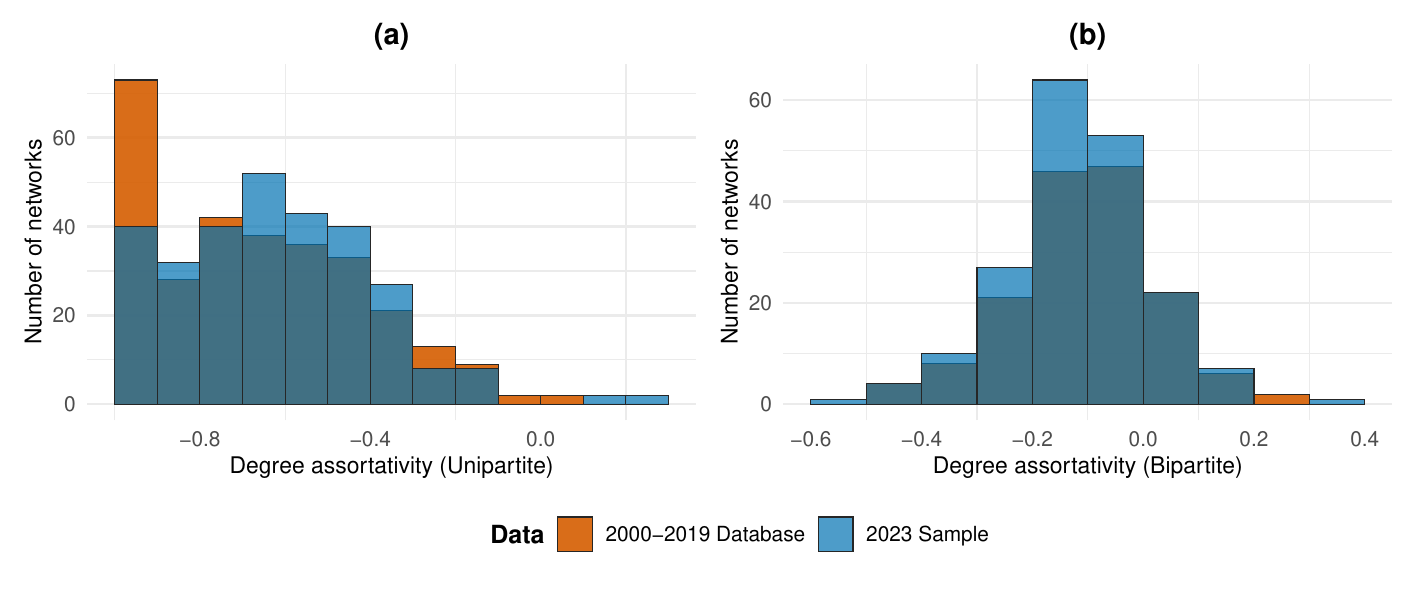}
    \caption{Distributions of degree assortativity in the previous database 2000-2019 (orange) and the 2023 sample (blue) for (a) unipartite networks and (b) bipartite networks. Both histograms use a bin width of 0.1.}
    \label{fig:placeholder}
\end{figure}

\begin{figure}[H]
    \centering
    \includegraphics[width=\linewidth]{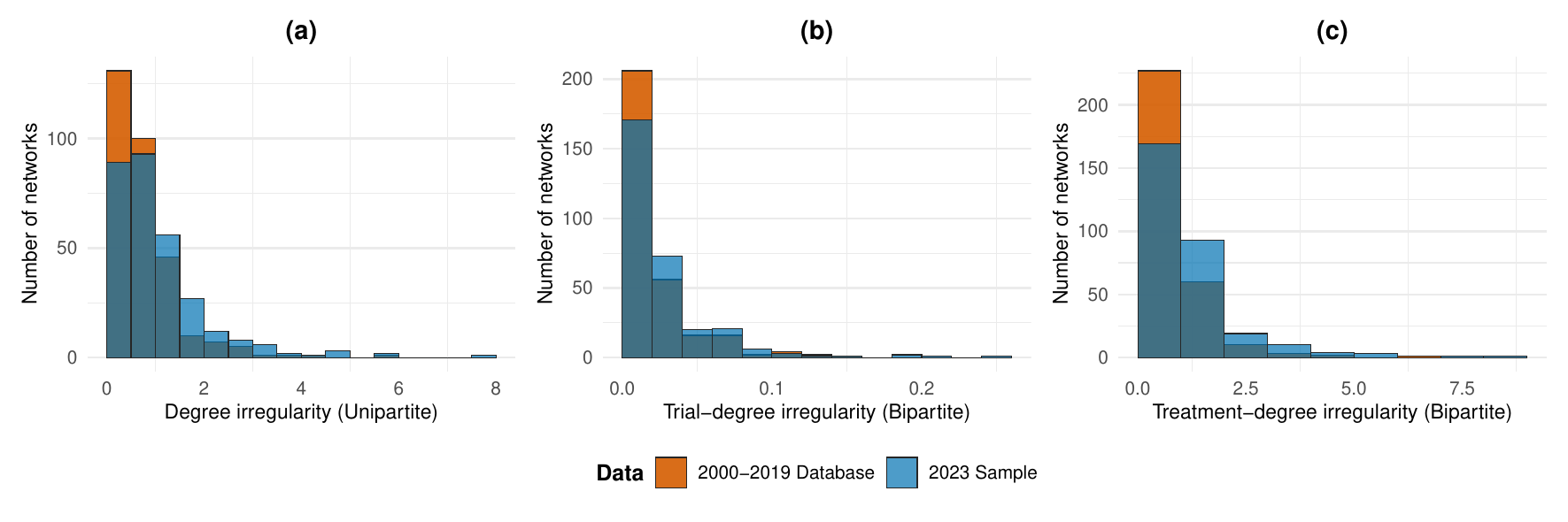}
    \caption{Distributions of degree irregularity in the previous database 2000-2019 (orange) and the 2023 sample (blue) for (a) unipartite networks, using a bin width of 0.5; (b) trial nodes in bipartite networks, using a bin width of 0.02; and (c) treatment nodes in bipartite networks, using a bin width of 1.}
    \label{fig:placeholder}
\end{figure}

\begin{figure}[H]
    \centering
    \includegraphics[width=\linewidth]{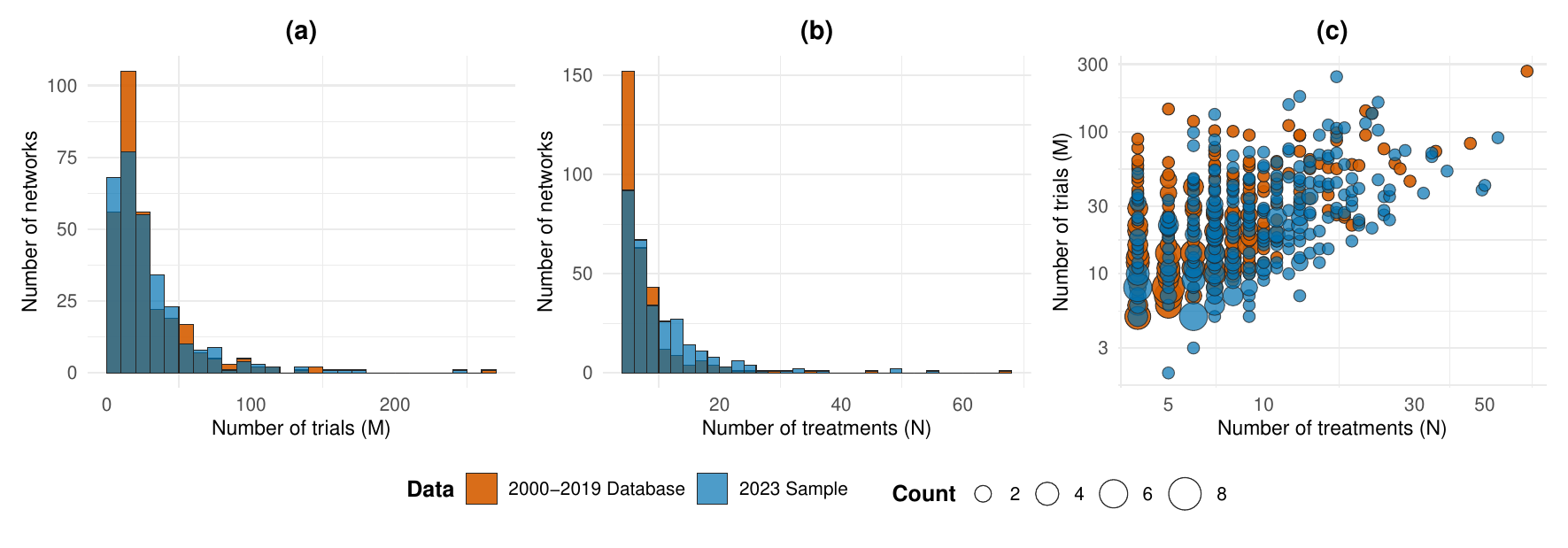}
    \caption{Network-size distributions in the previous database 2000-2019 (orange) and the 2023 sample (blue). Panels show (a) the number of trials ($M$; bin width 10), (b) the number of treatments ($N$; bin width 2), and (c) the relationship between $N$ and $M$ on logarithmic axes. Point size in panel (c) indicates the number of networks with the same combination of $M$ and $N$.}
    \label{fig:placeholder}
\end{figure}
\end{document}